\documentclass[12pt,english,floatfix,showkeys,superscriptaddress,aps,prd,preprint]{revtex4}
\usepackage[latin1]{inputenc}
\usepackage[T1]{fontenc}
\usepackage{lmodern}
\usepackage{amsmath}
\usepackage{amssymb}
\usepackage{graphicx}
\usepackage{float}
\usepackage{esint}
\usepackage{dcolumn}
\usepackage{babel}
\usepackage{csquotes}
\usepackage{color}

\usepackage[normalem]{ulem}
\newif\ifeditorialreview
\editorialreviewfalse

\usepackage{caption}
\usepackage{subcaption}
\usepackage{slashed}
\usepackage{simplewick}
\usepackage{tikz-feynman}
\usepackage[]{tikz-feynman}
\usepackage{amsmath,latexsym}
\usepackage{ragged2e}
\usepackage{booktabs}

\usepackage{cancel}

\usepackage{hyperref}
\hypersetup{
    colorlinks,
    citecolor=blue,
    filecolor=green,
    linkcolor=purple,
    urlcolor=red,
}

\usepackage{slashed}

\usepackage{hyperref}
\hypersetup{colorlinks,breaklinks,
			citecolor=[rgb]{0,0.0,1.0},
            urlcolor=[rgb]{0.0,0.0,1.0},
            linkcolor=[rgb]{0,0.5,0.9}}

\begin{document}

\title{Asymptotically Safe Gravity Effects on Non-Linear Electrodynamics Black Holes}

\author{M. C. Ara\'{u}jo}
\email{michelangelo.araujo@ufca.edu.br}
\affiliation{Universidade Federal do Cariri (UFCA), Av. Tenente Raimundo Rocha, \\ Cidade Universit\'{a}ria, Juazeiro do Norte, Cear\'{a}, CEP 63048-080, Brasil}

\author{M. Nilton}
\email{matheus.nilton@ufersa.edu.br}
\affiliation{Universidade Federal Rural do Semi-\'Arido, 59515-000,
Campus Angicos, Angicos, Rio Grande do Norte, Brazil.}

\author{J. Furtado}
\email{job.furtado@ufca.edu.br}
\affiliation{Universidade Federal do Cariri (UFCA), Av. Tenente Raimundo Rocha, \\ Cidade Universit\'{a}ria, Juazeiro do Norte, Cear\'{a}, CEP 63048-080, Brasil}

\author{C. R. Muniz}
\email{celio.muniz@uece.br}
\affiliation{Universidade Estadual do Cear\'{a}, FECLI, 63.502-253, Iguatu, CE, Brazil}

\begin{abstract}
We investigate an asymptotically safe gravity-inspired improvement of a charged black hole supported by nonlinear electrodynamics. Using the Kretschmann scalar of the classical geometry to set the RG scale, we compare two complete expressions for the running Newton coupling, denoted schemes C and B. Both prescriptions render the central curvature invariants finite, producing an anti-de Sitter-like core for nonvanishing charge and a de Sitter-like core in the uncharged limit. The corrections also modify the horizon structure and can restore three-horizon configurations absent in the classical solution. We examine black hole thermodynamics and thermodynamic topology, finding quantitative differences between the two schemes but the same $W^{0+}$ topological classification within the investigated parameter range. We further obtain rigorous lower bounds on scalar greybody factors and investigate null geodesics and geometric shadows for finite-distance observers. Overall, scheme C generally produces stronger modifications than scheme B, while both prescriptions preserve key qualitative features of the resulting geometries.
\end{abstract}


\maketitle

\section{Introduction}\label{intro}

Black holes provide a setting in which the limits of classical general relativity can be examined through both strong-curvature geometry and exterior observables. Under appropriate assumptions, the Hawking--Penrose theorems imply geodesic incompleteness \cite{Hawking:1973uf}; in the Schwarzschild and Reissner--Nordstr\"om (RN) solutions, curvature invariants also diverge at the center. Quantum-gravitational modifications may change this behavior, but their consequences need not be confined to the central region. The same correction that changes the high-curvature core can shift horizon positions and thereby alter the region accessible to an exterior observer. Thermodynamic response, wave propagation, and photon trajectories provide complementary ways of examining these changes.

Asymptotically safe gravity (ASG) offers one route toward a quantum theory of the gravitational field. In Weinberg's proposal, the RG flow approaches a non-Gaussian ultraviolet fixed point with finitely many relevant directions \cite{Weinberg:1980gg}. Evidence for such a fixed point has been obtained in functional RG studies using different gravitational truncations and gravity-matter systems \cite{Reuter:1996cp,Souma:1999at,Lauscher:2001ya,Litim:2003vp,Niedermaier:2006wt,Eichhorn:2018yfc}. This fixed-point picture motivates the study of scale-dependent gravitational couplings. Its existence and predictive consequences beyond the approximations employed remain under investigation \cite{Percacci:2017fkn,Reuter:2019byg,Bonanno:2020bil}.

A practical way to investigate possible black hole signatures of ASG is to replace the classical Newton coupling by a running coupling $G(k)$, with the RG scale $k$ identified through a geometric quantity. This solution-improvement procedure was introduced for Schwarzschild black holes by Bonanno and Reuter \cite{Bonanno:2000ep} and has been applied to charged, rotating, higher-dimensional, and cosmological settings \cite{Ishibashi:2021kzn,Ruiz:2021qfp,Reuter:2010xb,Falls:2010he,Bonanno:2001hi,Koch:2013owa,Platania:2023bh,Eichhorn:2022bhh,Spina:2025review}. Depending on the RG trajectory and scale identification, the effective geometry can acquire a different horizon structure or a finite-curvature core. The improved metric is an effective geometry; in charged spacetimes, an improvement of the field equations may also require running matter couplings. The choice of scale identification also matters: the same $G(k)$ can produce different radial dependences when paired with different geometric prescriptions. A meaningful comparison between RG trajectories should therefore keep the scale identification fixed, so that differences can be attributed to the prescribed gravitational flow rather than to a simultaneous change in how $k$ is defined.

Recent studies have compared black hole geometries generated by different gravitational RG trajectories and examined their implications for radiation, quasinormal modes, and optical observables \cite{Bonanno:2025dry}. The treatment of charged black hole thermodynamics introduces further questions about the running couplings and the underlying equations of motion \cite{Chen:2026qic}. Related calculations for improved Schwarzschild backgrounds have explored thermodynamics, scalar transmission, shadows, and thermodynamic topology \cite{Muniz:2026ir,Alencar:2026nis}. In a different modified-gravity framework, charged black holes in $R^2$-dRGT massive gravity have also been investigated in connection with their thermodynamic properties and thin-disk phenomenology \cite{Akbarieh:2023rkk}. These studies motivate examining whether differences between gravitational RG prescriptions survive when the classical background contains a nonlinear electromagnetic source. In that setting, a change in the metric can reflect both the nonlinear electromagnetic stress tensor and the RG improvement of the gravitational sector. 

Nonlinear electrodynamics (NLE) changes the stress tensor of a charged configuration and thus its geometry. Some NLE models support regular black holes, although nonlinearity alone does not ensure regularity or physical consistency \cite{Ayon-Beato:1998hmi,Sorokin:2021tge}. Causality, energy conditions, and the appropriate weak-field limit remain relevant constraints \cite{Russo:2024cec,Russo:2026bhn}. Here we consider the static limit of the quartic-vector-potential branch constructed by Galindo-Uriarte and Bret\'on \cite{Galindo-Uriarte:2024rgy}. The term ``quartic'' refers to the vector-potential solution, not to an assumed fourth-order NLE Lagrangian. Its metric generalizes RN through an NLE parameter $\lambda$ while retaining a central curvature singularity. For suitable $\lambda<0$, three positive horizons occur, the outermost being cosmological-type despite the absence of an explicit cosmological constant. The spacetime is neither asymptotically flat nor asymptotically de Sitter: the NLE correction introduces a term linear in the radial coordinate in the metric function. Consequently, the outer static region differs from the familiar asymptotically flat RN exterior. Its geometric, optical, thermodynamic, and perturbative properties have been investigated previously \cite{AraujoFilho:2024xhm,AraujoFilho:2024lsi}.

We study how a curvature-based RG improvement modifies this particular NLE geometry. The RG scale is determined from the Kretschmann invariant of the classical metric, $k(r)\propto[K_{\rm cl}(r)]^{1/4}$, and the running Newton coupling is evaluated using two trajectories, denoted C and B \cite{Bonanno:2025dry}. Both trajectories are retained in their full functional form. The NLE sector is kept classical, allowing us to isolate the effects of the chosen gravitational running. The use of the classical Kretschmann scalar gives a single local, coordinate-independent scale identification for both trajectories. This is an effective solution-improvement model, not a complete RG treatment of the coupled gravity-matter system; studies of charged configurations that incorporate running electromagnetic couplings illustrate the distinction~\cite{Ishibashi:2021kzn}.

Our first aim is to determine how the two trajectories affect the central curvature and the parameter range supporting three horizons. This includes identifying degenerate-horizon boundaries and distinguishing changes that occur in both schemes from shifts whose size is scheme-dependent. We then compare their event-horizon thermodynamics, using an effective first-law prescription for entropy, and examine the corresponding thermodynamic-topological structure \cite{Wei:2022dzw,Wei:2022oek,Wei:2024gfz,Wu:2023uwo,Wu:2024asq,Silva:2025iip}. For a neutral, minimally coupled massless scalar field, we evaluate rigorous lower bounds on transmission rather than the exact greybody factors \cite{Visser1999,Boonserm2008,Gray2018}. Finally, we study photon spheres, critical impact parameters, and geometric shadows seen by static observers at finite radii, together with illustrative thin-disk images. Working at finite observer radius is important because the classical NLE background does not possess an asymptotically flat exterior in which a distant-observer shadow size could be defined in the usual way. The optical calculations follow null geodesics of the background spacetime.

Section~\ref{sec:classical} describes the classical NLE background. The curvature-based improvement and its geometric consequences are developed in Sec.~\ref{asump_safe_scen11}; thermodynamics and thermodynamic topology follow in Sec.~\ref{sec_thermodynamics}. Scalar transmission bounds are discussed in Sec.~\ref{sec:greybody}, and geodesics and shadows in Sec.~\ref{sec:geodesics_shadows}. Section~\ref{sec:conc} presents our conclusions. Unless otherwise stated, we use $G_0=c=\hbar=1$.

\section{A Nonlinear Electrodynamics Generalization of the Reissner-Nordstr\"{o}m solution}\label{sec:classical}

In Ref.~\cite{Galindo-Uriarte:2024rgy}, the authors obtained a rotating charged black hole solution within nonlinear electrodynamics, characterized by an additional electromagnetic parameter $\lambda$. Known as the quartic vector potential solution, this geometry generalizes the Kerr--Newman metric and recovers the standard Einstein--Maxwell result when $\lambda=0$. The parameter range $\lambda\leq0$ is particularly relevant because the corresponding classical electromagnetic energy-momentum tensor satisfies the weak and dominant energy conditions (WEC and DEC). For $\lambda<0$, however, the strong energy condition (SEC) is violated at sufficiently large radial distances. The condition $\lambda\leq0$ does not, by itself, guarantee the existence of a black hole event horizon, whose presence also depends on the mass and charge parameters. Furthermore, the nonlinear electromagnetic contribution modifies the asymptotic structure of the geometry, leading to non-asymptotically flat behavior and allowing for the formation of a cosmological-type horizon.

We consider the static limit of the solution in Ref.~\cite{Galindo-Uriarte:2024rgy}, that is, the nonlinear electromagnetic generalization of the Reissner-Nordstr\"{o}m (RN) solution, whose metric is given by
\begin{equation}\label{lineelementnlern}
    ds^2 = - f(r)\, dt^2 + \frac{1}{f(r)}\,  dr^2 + r^2\,  d\theta^2 + r^2\,  \sin^2 \theta\, d\varphi^2,
\end{equation}
where
\begin{equation}\label{metricfunctionnlern}
    f(r) = 1 - \frac{2\, M}{r} + \frac{Q^2}{r^2}\, (1 + \lambda\,  r^3). 
\end{equation} 
Here, $M$ denotes the mass parameter of the solution and $Q$ is the
effective electromagnetic charge, with $Q^{2}=Q_{e}^{2}+Q_{m}^{2}$, where $Q_{e}$ and $Q_{m}$ are the electric and magnetic charges, respectively. Since the spacetime is not asymptotically flat for $\lambda\neq0$, $M$ should not, in general, be identified with an ADM mass. Nevertheless, it continuously reduces to the usual Reissner-Nordstr\"om mass in the Maxwell limit
$\lambda\rightarrow0$. 

The metric in Eq.~\eqref{lineelementnlern}, extensively investigated in Refs.~\cite{AraujoFilho:2024xhm,AraujoFilho:2024lsi}, can describe a charged black hole with three distinct positive horizons, corresponding to the inner, event, and cosmological horizons, depending on the values of $M$, $Q$, and $\lambda$. These horizons are determined by the positive roots of Eq.~\eqref{metricfunctionnlern}. For $\lambda<0$ and $M,Q>0$, the existence of three distinct positive roots is equivalent to the positivity of the discriminant of the cubic equation $r^2f(r)=0$, yielding
\begin{equation}\label{condtionlambmq}
    4(M^2-Q^2)
    +32\lambda M^3Q^2
    -36\lambda MQ^4
    -27\lambda^2Q^8>0.
\end{equation}
Unlike the standard Reissner--Nordstr\"om solution, the presence of three distinct horizons does not necessarily require $M>|Q|$, since the nonlinear electromagnetic contribution modifies the admissible parameter domain.

\begin{figure}[t]
    \centering
\includegraphics[width=0.55\textwidth]{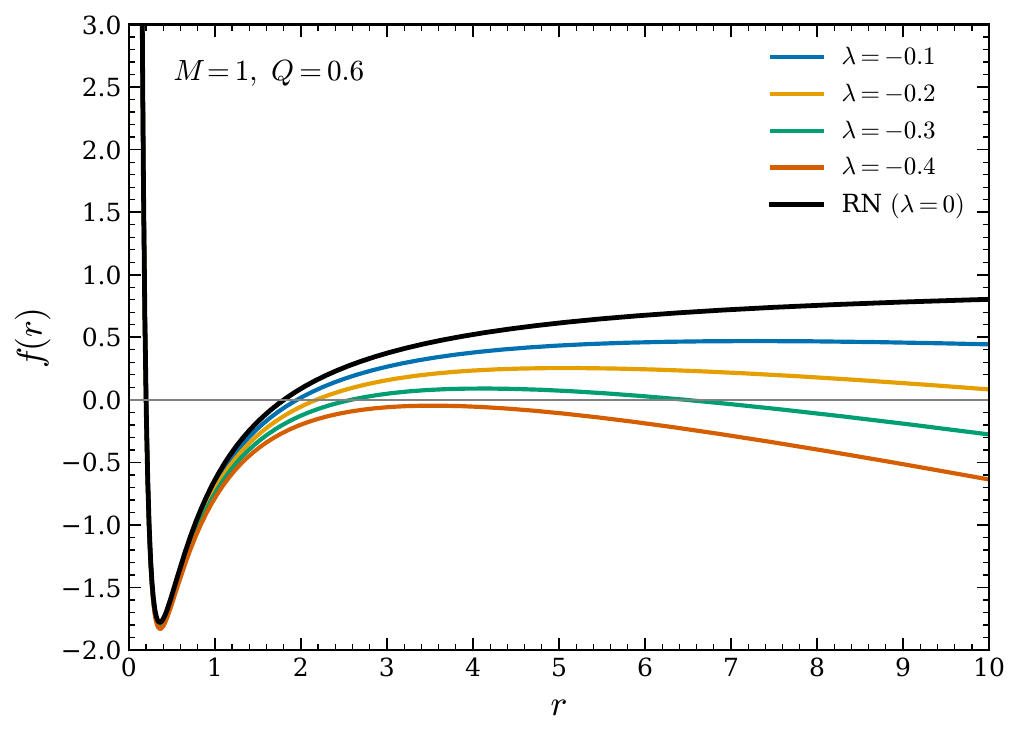}
\caption{\justifying Classical metric function $f(r)$ for $M=1$, $Q=0.6$, and selected values of the nonlinear electrodynamics parameter $\lambda$. The black curve represents the Reissner--Nordstr\"om limit ($\lambda=0$).}
\label{fig:funcmetric}
\end{figure}

\begin{figure}[t]
\centering
\includegraphics[width=0.95\textwidth]{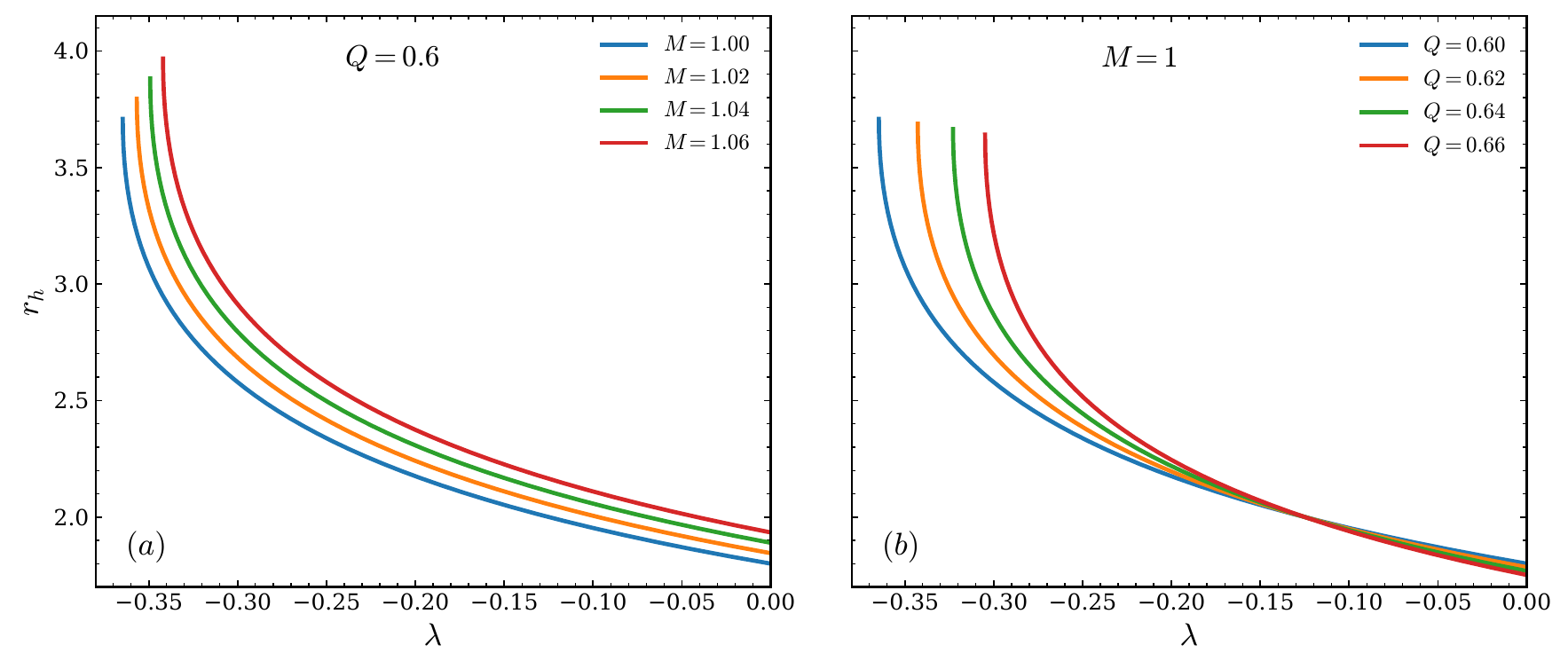}
\caption{\justifying Event-horizon radius $r_h$ as a function of the nonlinear electrodynamics parameter $\lambda$. Panel (a) shows the dependence on the mass parameter $M$ at fixed $Q=0.6$, while panel (b) shows the dependence on the effective electromagnetic charge $Q$ at fixed $M=1$. The curves are restricted to configurations admitting three distinct positive horizons, with their left endpoints approaching the event-cosmological horizon merger.}
\label{raiohorizonlamb}
\end{figure}

Figure~\ref{fig:funcmetric} illustrates the behavior of $f(r)$ for different values of the nonlinear electromagnetic parameter $\lambda$. For the parameter choices considered, decreasing $\lambda$ beyond a critical value causes the event and cosmological horizons to merge and subsequently disappear, leaving a single positive root continuously connected to the former inner-horizon branch. This remaining root does not represent an event horizon of the black hole configuration investigated here. Figure~\ref{raiohorizonlamb} further illustrates the dependence of the event-horizon radius $r_h$ on $\lambda$ for selected values of (a) the mass $M$ and (b) the electromagnetic charge $Q$. As $\lambda$ becomes more negative, $r_h$ increases until it coincides with the cosmological horizon at a critical value $\lambda_c$, characterized by $f(r_c)=f'(r_c)=0$. Below this threshold, the three-horizon black hole structure ceases to exist. Within the parameter ranges investigated, increasing either $M$ or $Q$ shifts $\lambda_c$ toward zero, narrowing the admissible interval of negative values of $\lambda$.

The critical value associated with the event-cosmological horizon merger is particularly relevant for massive black holes. Introducing the dimensionless variables $x=r/M$, $q=Q/M$, and $\bar{\lambda}=\lambda M^3$, it can be written as
\begin{equation}
\bar{\lambda}_c
=\frac{2(1-x_c)}{3q^2x_c^2},
\end{equation}
with $x_c=2+\sqrt{4-3q^2}.$ For a fixed nonzero charge-to-mass ratio $q$, this implies $\lambda_c\propto M^{-3}$, so the allowed magnitude of the dimensional parameter $\lambda$ decreases as the black hole mass increases. In the weak-charge regime ($q\ll1$), however, the critical value reduces to $\lambda_c\simeq-1/(8MQ^2)$, showing that smaller charges weaken this constraint at fixed mass. These constraints delimit the perturbative regime. Sufficiently close to the RN limit ($\lambda=0$), the event horizon radius can be expanded to first order in $\lambda$ as
\begin{equation}\label{horizonraionlern}
r_h \approx M+\sqrt{M^2-Q^2}
-\frac{\lambda Q^2\left(M+\sqrt{M^2-Q^2}\right)^3}
{2\sqrt{M^2-Q^2}}.
\end{equation}
This approximation applies to nonextremal configurations ($M>|Q|$), provided that the first-order correction remains sufficiently small compared with the RN horizon radius. In particular, since $\lambda$ is negative, the leading-order correction is positive, consistently with the behavior observed in Fig.~\ref{raiohorizonlamb}. The curves for different electric charges intersect at $\lambda=-1/(8M^3)$, where the event horizon radius takes the charge-independent value $r_h=2M$. This behavior results from an exact cancellation between the Maxwell contribution and the nonlinear electromagnetic correction to the metric function, leading to a reversal in the dependence of $r_h$ on the electric charge.

The solution~\eqref{lineelementnlern} is singular at the origin, as suggested by Fig.~\ref{fig:funcmetric} and confirmed by the Ricci and Kretschmann scalars, given respectively by
\begin{equation}\label{ricciscalarnlern}
    R = -6\, \lambda \, \frac{Q^2}{r}
\end{equation}
and
\begin{equation}\label{Kretshnlern}
    K = \frac{48\,  M^2}{r^6}
- \frac{96\,  M\,  Q^2}{r^7}
+ \frac{56\, Q^4}{r^8} - \frac{8\, Q^4}{r^5}\, \lambda + \frac{8\, Q^4}{r^2}\, \lambda^2.
\end{equation} 
A cosmological horizon can arise even though the geometry is not asymptotically de Sitter. From Eq.~\eqref{metricfunctionnlern} one finds $f(r)\sim \lambda Q^{2}r$ in the $r\to \infty$ limit, 
whereas an asymptotically de Sitter spacetime would instead satisfy
$f(r)\sim 1-\Lambda r^{2}/3$. Moreover, although the Ricci and Kretschmann scalars in Eqs. \eqref{ricciscalarnlern} and \eqref{Kretshnlern} vanish asymptotically ($r \to \infty$), the metric does not approach the Minkowski form. Therefore, the spacetime becomes asymptotically curvature-flat, but it is neither asymptotically flat in the ADM sense nor asymptotically de Sitter. However, since $\lambda<0$, the linear term drives the metric function toward negative values at sufficiently large radii, allowing for the appearance of a cosmological-type horizon. This conclusion is reinforced by the invariant relation
\begin{equation}
g^{\mu\nu}\nabla_{\mu}r\nabla_{\nu}r=f(r),
\end{equation}
where $r$ denotes the areal radius. In asymptotically flat spacetimes this invariant approaches unity as $r\rightarrow\infty$, whereas in the present solution one finds
\begin{equation}
g^{\mu\nu}\nabla_{\mu}r\nabla_{\nu}r
\sim
\lambda Q^{2}r,
\end{equation}
which does not admit the Minkowski asymptotic limit. The absence of asymptotic flatness is thus coordinate independent.

\section{Curvature-based RG improvement}
\label{asump_safe_scen11}

Three approaches are commonly used to incorporate running gravitational couplings: solution improvement, equation improvement, and action improvement \cite{Ishibashi:2021kzn,Moti:2018rho,Moti:2017orf}. In the first approach, the scale dependence of the gravitational couplings is directly introduced into a given classical solution, typically by promoting the classical constants to running quantities and establishing an appropriate identification between the renormalization group (RG) scale and the spacetime coordinates. In the equation improvement approach, the running couplings are instead incorporated at the level of the gravitational field equations, which are subsequently solved to determine the quantum improved geometry. Finally, in the action improvement approach, the scale-dependent couplings are introduced directly into the effective action, from which the corresponding modified field equations are derived by variation. Although these prescriptions share the same underlying RG input, they need not lead to equivalent effective geometries, particularly in the strong-field regime. We adopt solution improvement. In spherical symmetry, quantum improved metrics obtained in this way can be related to solutions of the field equations derived from an RG improved Einstein-Hilbert action in the ultraviolet regime \cite{Koch:2013owa2}. This procedure is also analogous, in spirit, to the treatment of quantum corrections through scale-dependent couplings in quantum electrodynamics \cite{dittrich1985effective,Bonanno:2000ep}.

To apply the renormalization group to a gravitational system, we identify the scale $k$ with a physical scale of the underlying spacetime. Commonly, such a scale identification is parametrized as
\begin{equation}\label{scaleidentificationkxid}
k(r)=\frac{\xi}{D(r)},
\end{equation}
where $\xi$ is dimensionless and $D(r)$ is a characteristic geometric length. This relation does not prescribe a unique scale setting: radial-coordinate and proper-distance choices have been used extensively, but their interpretation depends on the background geometry \cite{Bonanno:2000ep,Pawlowski:2018swz}.

Proper-distance prescriptions may depend on the integration path and on whether the classical or improved geometry is used \cite{Bonanno:2000ep,Reuter:2004nv,Emoto:2005te,Pawlowski:2018swz}. Here we avoid a radial-distance approximation and instead choose a local, coordinate-invariant scale built from the classical Kretschmann scalar:
\begin{equation}\label{drchikrkinf}
D(r)=\frac{1}{\chi\left[K(r)-K_{\infty}\right]^{1/4}},
\end{equation}
where $\chi$ is a dimensionless constant, $K(r)=R_{\mu\nu\rho\sigma}R^{\mu\nu\rho\sigma}$ and $K_{\infty}=K(r\rightarrow\infty)$.
This prescription naturally yields $D(r)\rightarrow\infty$ and hence $k(r)\rightarrow0$ in the asymptotic region, provided that $K(r)\rightarrow K_{\infty}$. One advantage of this choice is that the Kretschmann invariant remains nonzero at finite radial distances in the Schwarzschild vacuum geometry, in contrast to the Ricci scalar. Although the Ricci scalar is generally nonzero in the nonlinear electrodynamics considered here, the use of the Kretschmann invariant ensures that the scale setting remains nontrivial in the vacuum limit.

In the functional RG approach, the coarse-graining procedure requires the introduction of a regulator function, whose precise form is not unique. Different choices of the regulator correspond to different regularization schemes and may lead to distinct RG trajectories. Following Ref.~\cite{Bonanno:2025dry}, we consider two such prescriptions, namely
\begin{eqnarray}\label{gcwithk}
    G_{\text{C}}(k) = \frac{1}{1+\omega\, k^2},
\end{eqnarray}
and
\begin{eqnarray}\label{gbwithk}
    G_{\text{B}}(k) = \frac{1}{\frac{1}{2}\,\omega \, k^2
    + \sqrt{1+\left(\frac{1}{2}\,\omega \, k^2\right)^2}},
\end{eqnarray}
referred to as schemes C and B, respectively. They provide two distinct forms of the running Newton coupling and allow us to assess the sensitivity of the improved geometry to that choice. We use a minimal solution-improvement prescription in which only Newton's coupling is scale dependent \cite{Reuter:2000nt,Ruiz:2021qfp}; the electromagnetic parameters, including $\lambda$, are held fixed. Keeping the matter couplings fixed isolates the contribution of gravitational running. We retain the complete expressions for $G_{\mathrm C}(k)$ and $G_{\mathrm B}(k)$ in this construction. The local combination $\omega_{\mathrm{eff}}\sqrt{K(r)}$ measures the strength of the running in this ansatz.

Combining Eqs.~\eqref{metricfunctionnlern}, \eqref{Kretshnlern}, \eqref{scaleidentificationkxid}, \eqref{drchikrkinf}, \eqref{gcwithk} and \eqref{gbwithk}, the quantum-improved metric functions in the C and B schemes can be written as
\begin{eqnarray}\label{fcimproved}
    f_i(r) = 1+G_i(r)\left[ \frac{Q^2}{r^2}\,(1+\lambda\,r^3)-\frac{2\,M}{r}\right],
\end{eqnarray}
with $i=\text{C, B}$,
\begin{eqnarray}\label{gcrwcK}
    G_{\text{C}}(r) = \frac{1}{1+\omega_{\text{eff}}\,\sqrt{K}}
\end{eqnarray}
and
\begin{eqnarray}\label{gbrwbK}
    G_{\text{B}}(r) = \frac{1}{\frac{\omega_{\text{eff}}}{2}\,\sqrt{K}
    +\sqrt{1+K\,\left(\frac{\omega_{\text{eff}}}{2}\right)^2}}.
\end{eqnarray}
Here, we have also defined $\omega_{\text{eff}}=\chi^2\,\omega$.

\begin{figure}[t]
    \centering
\includegraphics[width=1\textwidth]{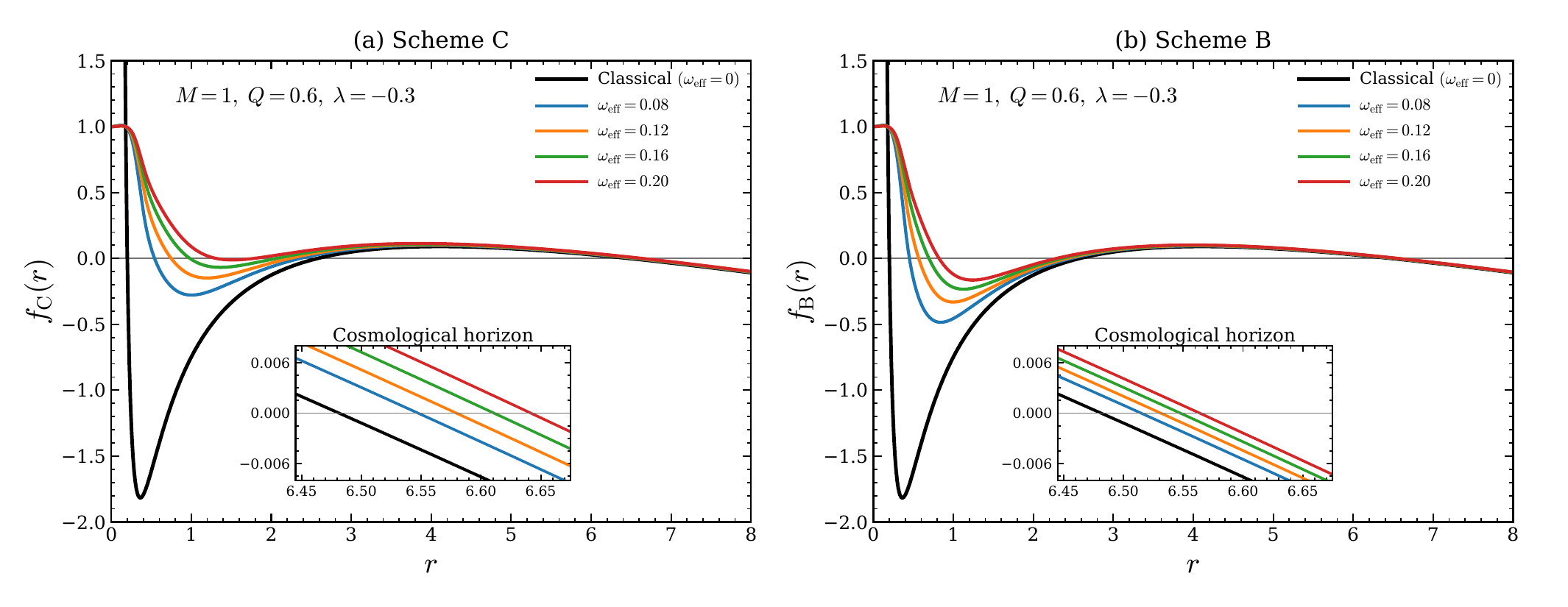}
\caption{\justifying RG-improved metric functions $f_i(r)$ in scheme C (a) and scheme B (b), for $M=1$, $Q=0.6$, $\lambda=-0.3$, and selected values of $\omega_{\mathrm{eff}}$. The black curves denote the common classical limit ($\omega_{\mathrm{eff}}=0$), while the insets magnify the region near the cosmological-type horizon.}
\label{f_c_b_r_effective}
\end{figure}

\begin{figure}[t]
    \centering
\includegraphics[width=\textwidth]{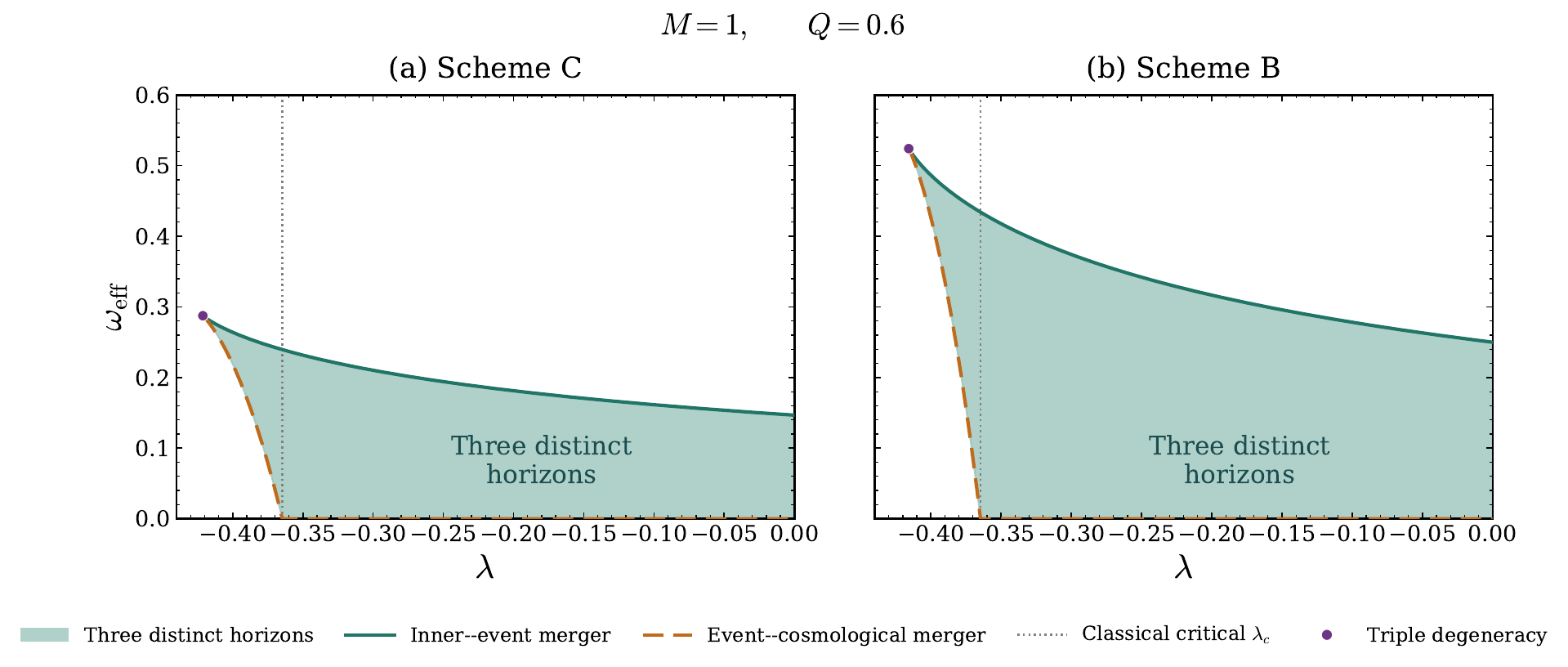}
\caption{\justifying Regions of the $(\lambda,\omega_{\mathrm{eff}})$ parameter plane admitting three distinct positive horizons for $M=1$ and $Q=0.6$, in scheme C (a) and scheme B (b). Shaded areas indicate the admissible three-horizon configurations. Solid and dashed boundaries correspond to inner-event and event-cosmological horizon mergers, respectively. The dotted vertical line marks the classical critical value $\lambda_c$, and the dot marks triple-horizon degeneracy.}
\label{fig_three_distinct_horizons}
\end{figure}

As shown in Fig.~\ref{f_c_b_r_effective}, the deviations of the RG-improved metric functions from the classical solution grow as $\omega_{\mathrm{eff}}$ increases. These modifications are more pronounced at small radial distances, where the classical curvature is stronger. In both schemes, increasing $\omega_{\mathrm{eff}}$ shifts the inner horizon outward and the event horizon inward, bringing them progressively closer together. Meanwhile, the cosmological horizon undergoes a smaller outward displacement, as highlighted in the insets. The corresponding parameter constraints are illustrated in Fig.~\ref{fig_three_distinct_horizons}, where the shaded regions indicate the existence of three distinct horizons. These regions are bounded by curves representing the merger of the inner and event horizons or of the event and cosmological horizons, which meet at a point of triple degeneracy. Compared with scheme C, scheme B allows larger values of $\omega_{\mathrm{eff}}$ within the parameter ranges considered. For certain values of $\lambda$ below the classical critical threshold, quantum-gravitational corrections can restore the three-horizon structure, even when it is absent in the classical solution.

\begin{figure}[t]
    \centering
\includegraphics[width=0.55\textwidth]{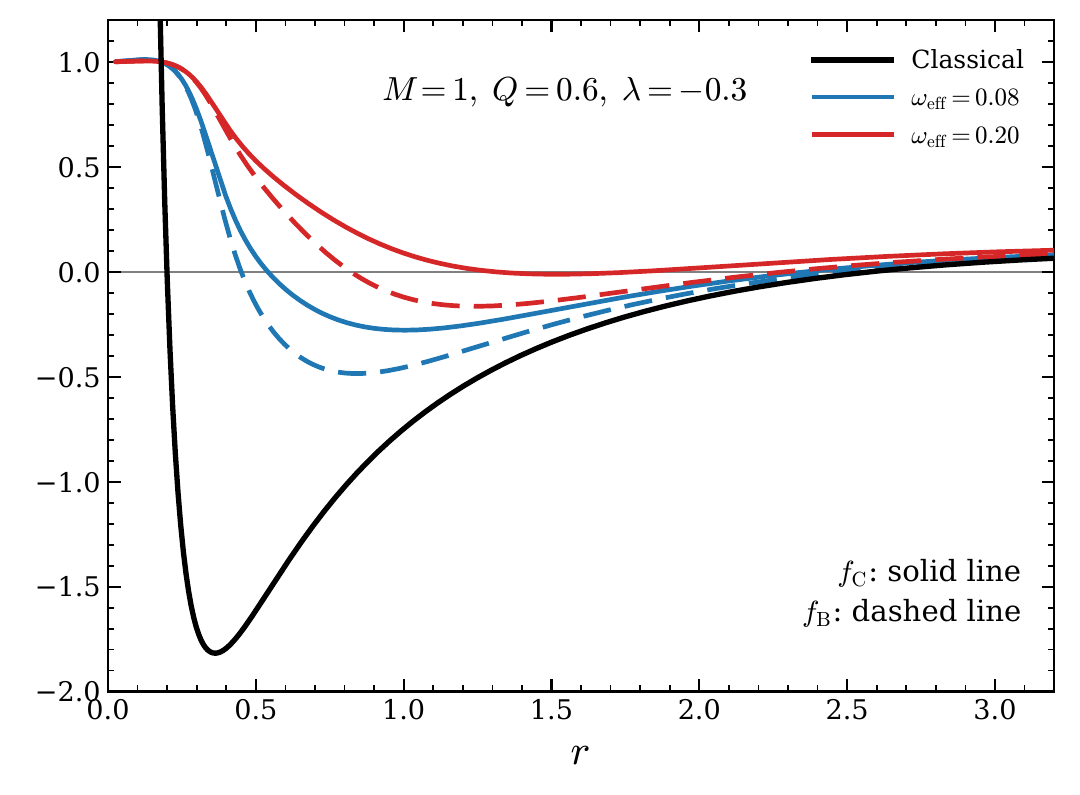}
\caption{\justifying Comparison of the RG-improved metric functions $f_{\mathrm C}(r)$ (solid curves) and $f_{\mathrm B}(r)$ (dashed curves), for $M=1$, $Q=0.6$, $\lambda=-0.3$, and selected values of $\omega_{\mathrm{eff}}$. The black curve represents the common classical limit ($\omega_{\mathrm{eff}}=0$).}
\label{f_C_and_f_B_effectives}
\end{figure}

The corrections are stronger in scheme C, despite the qualitative similarity of the two schemes. For $\omega_{\mathrm{eff}}>0$, the effective Newton couplings satisfy $G_{\mathrm{C}}(r)<G_{\mathrm{B}}(r)<1$, indicating a stronger suppression of the gravitational coupling in the scheme C. Consequently, the shifts in the horizon radii are larger in this scheme, as can be seen more clearly in Fig.~\ref{f_C_and_f_B_effectives}, where the metric functions of schemes C and B are compared directly. Furthermore, for any fixed positive value of $\omega_{\mathrm{eff}}$, both RG-improved metric functions approach unity as $r\to0$, in contrast to the divergent classical solution. We now examine the curvature invariants.

\begin{figure}[t]
    \centering
\includegraphics[width=1\textwidth]{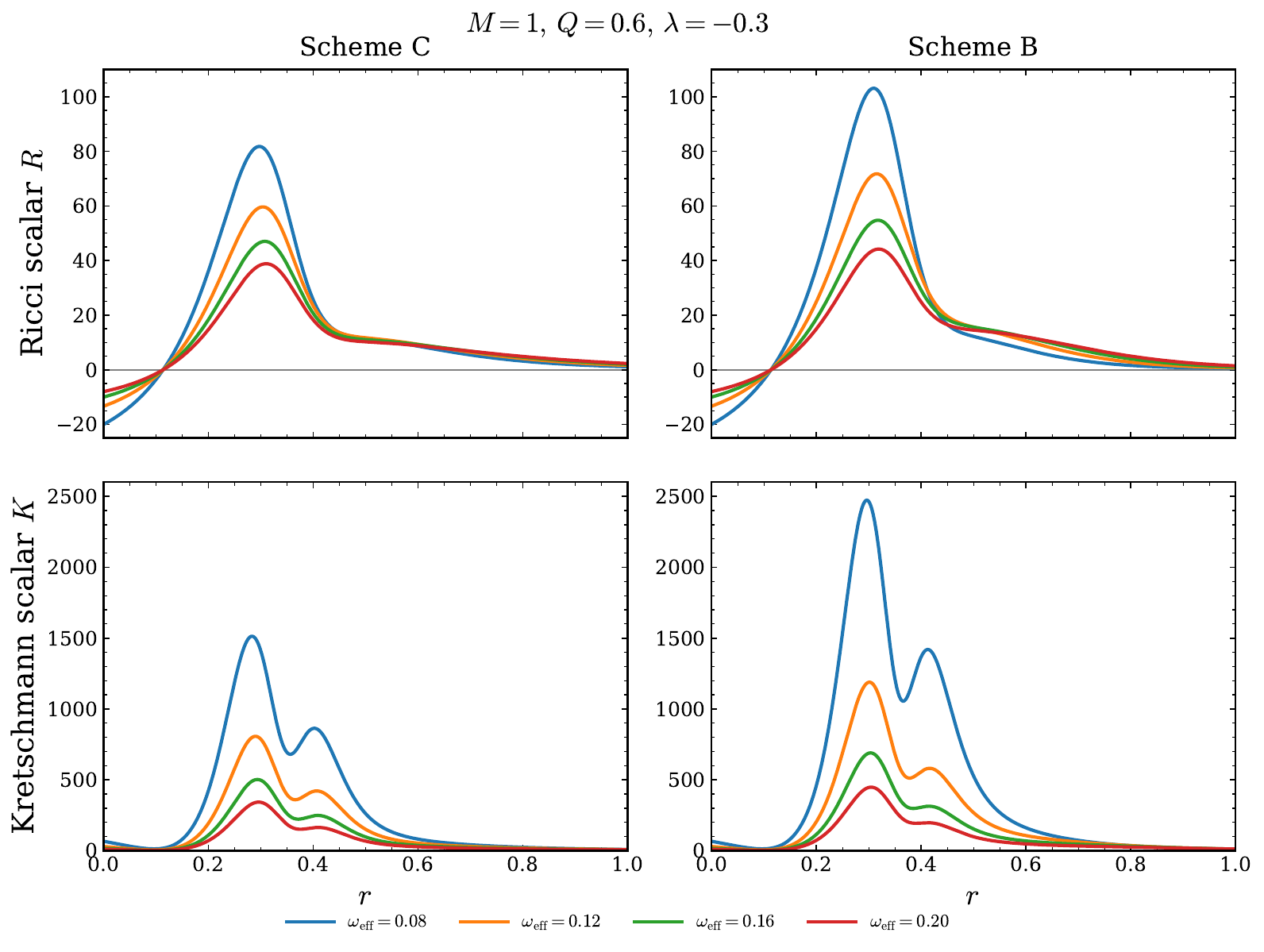}
\caption{\justifying Ricci scalar $R_i(r)$ (upper panels) and Kretschmann scalar $K_i(r)$ (lower panels) of the RG-improved geometries in scheme C (left) and scheme B (right). All curves are evaluated for $M=1$, $Q=0.6$, $\lambda=-0.3$, and selected values of $\omega_{\mathrm{eff}}$.}
\label{fig_Ricci_Kret_C_B}
\end{figure}

The Ricci and Kretschmann scalars associated with the RG-improved metrics, obtained by replacing $f(r)$ with $f_i(r)$ in Eq.~\eqref{lineelementnlern}, are shown in Fig.~\ref{fig_Ricci_Kret_C_B}. In both schemes, the curvature invariants remain finite as $r\to0$, in contrast to the divergent behavior of the classical solution. The invariants exhibit finite peaks at small radii, whose magnitudes decrease as $\omega_{\mathrm{eff}}$ increases. These peaks are more pronounced in scheme B, indicating a stronger reduction of curvature in scheme C. Despite these differences, both schemes approach the same finite values at the origin.

The near-origin behavior of the improved metric functions can be obtained analytically. For $Q\neq0$, the classical Kretschmann scalar, given by Eq.~\eqref{Kretshnlern}, behaves as
\begin{equation}
K(r)\approx\frac{56Q^4}{r^8},
\end{equation}
when $r\to 0$. Consequently, the leading ultraviolet behavior of the running Newton coupling is the same in both schemes,
\begin{equation}
G_i(r)\approx
\frac{r^4}{\sqrt{56}\omega_{\mathrm{eff}}Q^2}.
\end{equation}
Now, substituting this expression into the RG-improved metric function yields
\begin{equation}\label{fuvomegaeff}
f_i(r)=1+\frac{r^2}{\sqrt{56} \omega_{\mathrm{eff}}}
+\mathcal{O}(r^3),
\end{equation}
and since the expressions for the Ricci and Kretschmann scalars can be written as
\begin{equation}
R_i(r)=-f_i''(r)-\frac{4f_i'(r)}{r}
+\frac{2[1-f_i(r)]}{r^2},
\end{equation}
and
\begin{equation}
K_i(r)=[f_i''(r)]^2
+\frac{4[f_i'(r)]^2}{r^2}
+\frac{4[1-f_i(r)]^2}{r^4},
\end{equation}
we obtain the finite central values
\begin{equation}
R_i(0)=-\frac{6}{\sqrt{14}\omega_{\mathrm{eff}}},
\end{equation}
and 
\begin{equation}
K_i(0)=\frac{3}{7\omega_{\mathrm{eff}}^2}.
\end{equation}
Thus, the curvature divergences of the classical solution are absent in the effective improved metrics in both schemes.

Moreover, Eq.~\eqref{fuvomegaeff} can be written as
\begin{equation}
f_i(r)\approx1-\frac{\Lambda_{\mathrm{eff}}}{3}r^2,
\end{equation}
where
\begin{equation}
\Lambda_{\mathrm{eff}}
=-\frac{3}{\sqrt{56}\omega_{\mathrm{eff}}}.
\end{equation}
Since $\Lambda_{\mathrm{eff}}<0$, the near-origin geometry has an anti-de Sitter-like core. The leading central curvature depends only on $\omega_{\mathrm{eff}}$ and is independent of $M$, $Q$, and $\lambda$ for fixed nonzero $Q$. These parameters may nevertheless contribute at higher orders in the near-origin expansion.

The nature of the regular core changes in the uncharged limit, $Q=0$. In this case, the classical Kretschmann scalar exhibits the leading near-origin behavior $K(r)\sim48M^2/r^6$ as $r\to0$. Consequently, both RG-improvement schemes yield
\begin{equation}
    f_i(r)=1-\frac{r^2}{2\sqrt{3}\omega_{\mathrm{eff}}}
    +\mathcal{O}(r^5).
\end{equation}
The corresponding curvature invariants approach the finite central values
\begin{equation}
    R_i(0)=\frac{2\sqrt{3}}{\omega_{\mathrm{eff}}},
    \qquad
    K_i(0)=\frac{2}{\omega_{\mathrm{eff}}^2}.
\end{equation}
Unlike the charged case, the near-origin geometry is therefore of de Sitter type, with $\Lambda_{\mathrm{eff}}=\sqrt{3}/(2\omega_{\mathrm{eff}})>0$. Thus, the RG improvement removes the central curvature divergences in both cases, although the nature of the regular core depends on whether the black hole carries electromagnetic charge. Related anti-de Sitter-like cores have also been obtained in higher-curvature gravitational theories coupled to electromagnetic fields \cite{Hennigar:2025yqm} and in polymerized vacuum solutions inspired by loop quantum gravity \cite{Liu:2026xqf}, although the underlying regularization mechanisms differ from the one considered here.

\section{Thermodynamics}
\label{sec_thermodynamics}

We examine how the NLE parameter $\lambda$ and the RG parameter $\omega_{\mathrm{eff}}$ affect the Hawking temperature, entropy, and heat capacity, including their behavior near extremality. Since these solutions may possess both an event horizon and a cosmological horizon, their associated temperatures generally differ, so global thermal equilibrium cannot be assumed. We analyze the event-horizon thermodynamics separately for schemes C and B.

\subsection{Thermodynamics in scheme C}
\label{subsec_thermodynamics_C}

For scheme C, we write the improved metric function as
\begin{equation}\label{fc_thermo}
    f_{\mathrm{C}}(r)=
    \frac{f(r)+\omega_{\mathrm{eff}}\sqrt{K(r)}}
    {1+\omega_{\mathrm{eff}}\sqrt{K(r)}},
\end{equation}
where $f(r)$ and $K(r)$ denote the classical metric function and Kretschmann scalar given by Eqs.~\eqref{metricfunctionnlern} and~\eqref{Kretshnlern}, respectively. Since the denominator of Eq.~\eqref{fc_thermo} is strictly positive for $\omega_{\mathrm{eff}}\geq0$, the horizon radii are determined by
\begin{equation}\label{horizonC_thermo}
    f(r_h)+\omega_{\mathrm{eff}}\sqrt{K(r_h)}=0.
\end{equation}

For the thermodynamic analysis, we keep $Q$, $\lambda$, and $\omega_{\mathrm{eff}}$ fixed and use Eq.~\eqref{horizonC_thermo} to determine the mass parameter as a function of the event-horizon radius,
\begin{equation}\label{mass_C_thermo}
    M=M_{\mathrm{C}}(r_h;Q,\lambda,\omega_{\mathrm{eff}}).
\end{equation}
Since the classical Kretschmann scalar depends quadratically on $M$, the horizon condition can be reduced to an algebraic equation for the mass. Although an explicit solution can be obtained, we determine the relevant branch numerically, requiring that $r_h$ correspond to the event horizon of a configuration with three distinct positive horizons.

\begin{figure}[t]
    \centering
\includegraphics[width=1\textwidth]{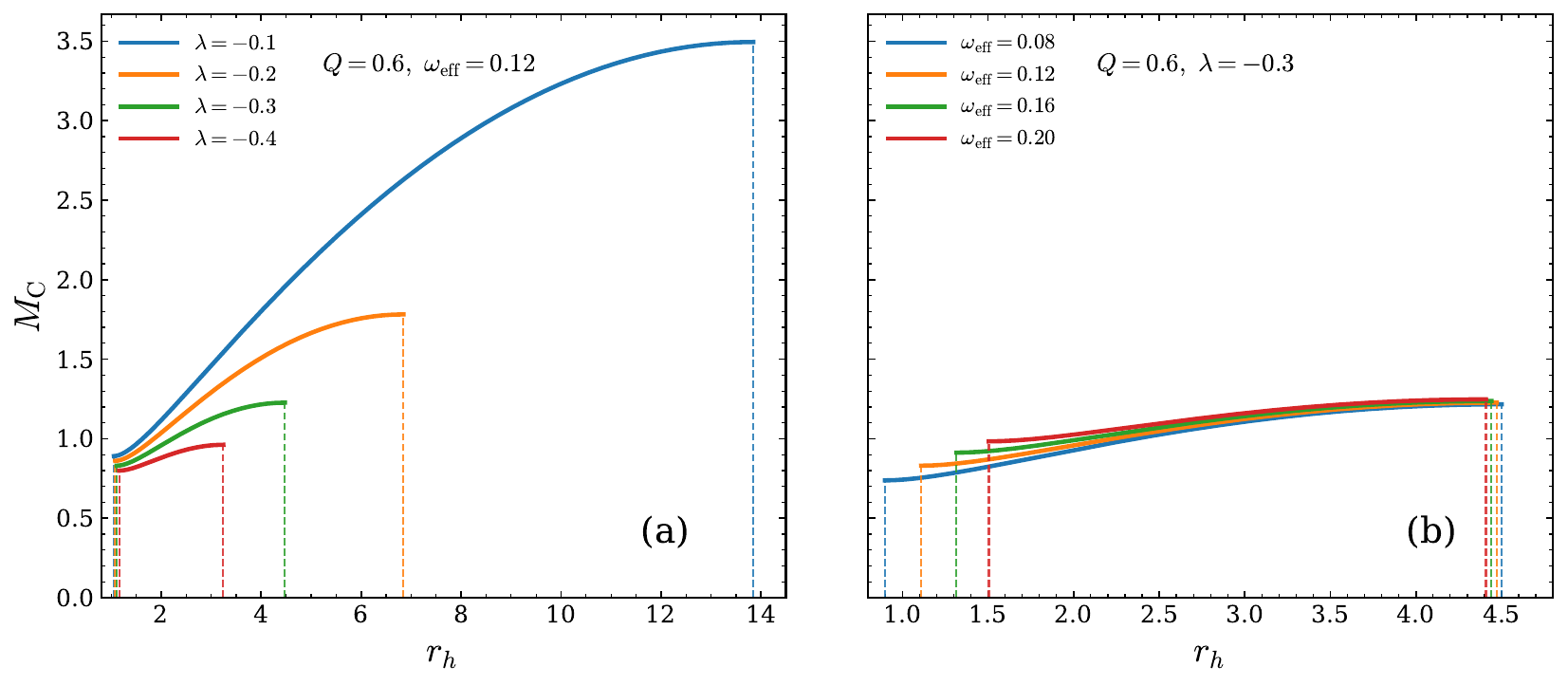}
\caption{\justifying Mass parameter $M_{\mathrm C}$ as a function of the event-horizon radius $r_h$ in scheme C, with $Q=0.6$. Panel (a) varies $\lambda$ at fixed $\omega_{\mathrm{eff}}=0.12$, whereas panel (b) varies $\omega_{\mathrm{eff}}$ at fixed $\lambda=-0.3$. The curves follow the admissible event-horizon branches, and vertical dashed lines mark their limiting degenerate configurations.}
\label{fig_Mc_vs_rh_painel}
\end{figure}

Figure~\ref{fig_Mc_vs_rh_painel} shows the mass parameter $M_{\mathrm{C}}$ as a function of the event-horizon radius $r_h$ for selected values of $\lambda$ and $\omega_{\mathrm{eff}}$. In both panels, the mass increases with $r_h$ along the physically admissible branches. As shown in panel (a), for fixed $\omega_{\mathrm{eff}}$, more negative values of $\lambda$ lead to smaller masses at a given horizon radius and considerably reduce the allowed range of $r_h$. In contrast, panel (b) shows that increasing $\omega_{\mathrm{eff}}$ shifts the mass curves upward and moves their lower endpoints toward larger radii, while their upper endpoints change only slightly. The vertical dashed lines indicate the boundaries of the three-horizon region, where two horizons merge. 

For a nondegenerate event horizon, the Hawking temperature is related to the surface gravity by
\begin{equation}
    T^{(\mathrm C)}_{\mathrm{H}}=\frac{\kappa}{2\pi}
    =\frac{1}{4\pi}f_{\mathrm{C}}'(r_h),
\end{equation}
where the normalization of the timelike Killing vector is fixed by the time coordinate appearing in the metric. Differentiating Eq.~\eqref{fc_thermo} and imposing the horizon condition, we obtain
\begin{equation}\label{TH_C}
    T^{(\mathrm C)}_{\mathrm{H}}=
    \frac{1}{4\pi}
    \frac{
    f'(r_h)+
    \displaystyle\frac{\omega_{\mathrm{eff}}K'(r_h)}
    {2\sqrt{K(r_h)}}
    }{
    1+\omega_{\mathrm{eff}}\sqrt{K(r_h)}
    }.
\end{equation}
All radial derivatives are evaluated at fixed $M$, $Q$, $\lambda$, and $\omega_{\mathrm{eff}}$. Substituting Eq.~\eqref{mass_C_thermo} into Eq.~\eqref{TH_C}, we obtain the Hawking temperature as a function of the event-horizon radius for fixed values of $Q$, $\lambda$, and $\omega_{\mathrm{eff}}$. 

\begin{figure}[t]
    \centering
\includegraphics[width=1\textwidth]{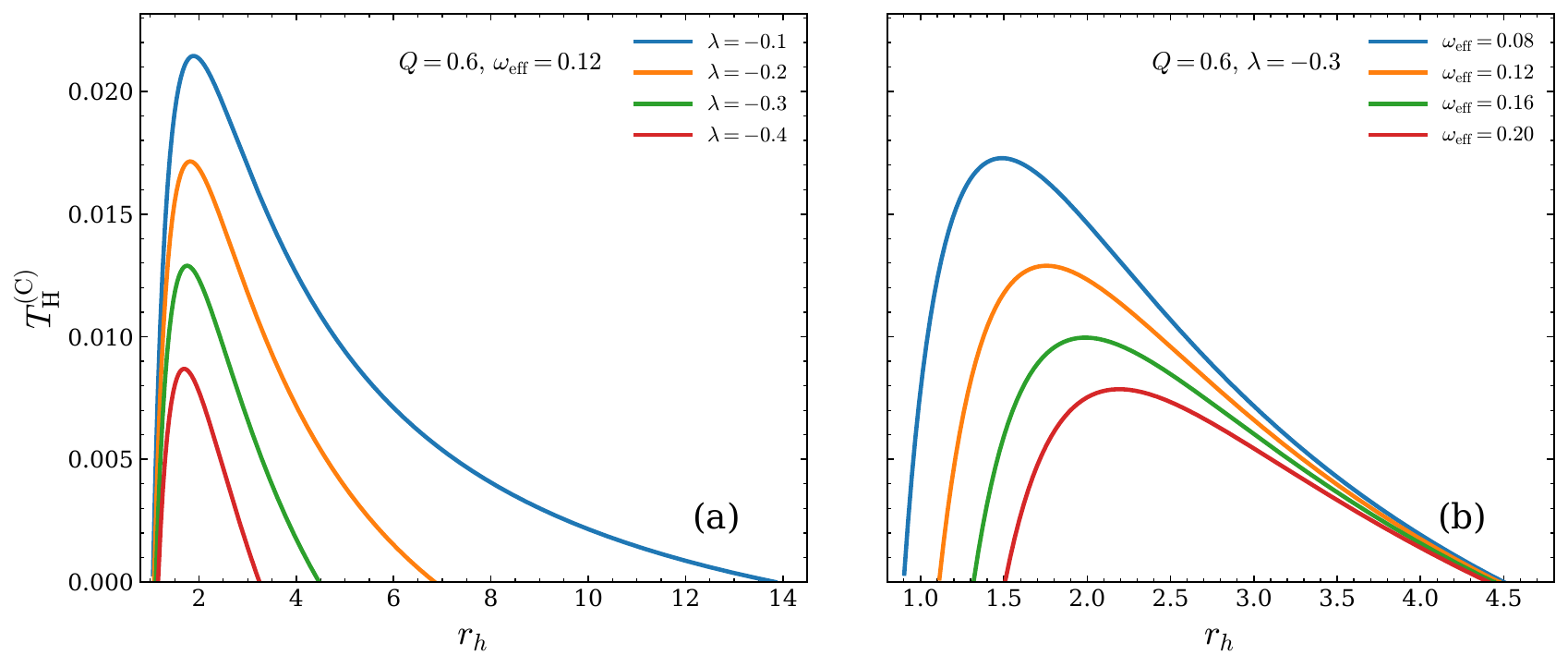}
\caption{\justifying Hawking temperature $T_{\mathrm H}^{(\mathrm C)}$ as a function of the event-horizon radius $r_h$ in scheme C, with $Q=0.6$. Panel (a) varies $\lambda$ at fixed $\omega_{\mathrm{eff}}=0.12$, whereas panel (b) varies $\omega_{\mathrm{eff}}$ at fixed $\lambda=-0.3$. The curves are restricted to the admissible event-horizon branches.}
\label{fig_temperatura_hawking_C_vs_rh_painel}
\end{figure}

The Hawking temperature is plotted against the event-horizon radius in Fig.~\ref{fig_temperatura_hawking_C_vs_rh_painel}. In both panels, the temperature exhibits a nonmonotonic behavior, increasing from zero to a maximum before decreasing toward zero as the horizon radius approaches its upper critical value. As shown in panel (a), more negative values of $\lambda$ lead to lower maximum temperatures and a narrower range of admissible horizon radii. Similarly, panel (b) shows that increasing $\omega_{\mathrm{eff}}$ reduces the maximum temperature and shifts its position toward larger radii. The vanishing temperature at both endpoints is associated with the merger of the inner and event horizons or of the event and cosmological horizons, consistently with the extremality conditions discussed below. 

As a consistency check, whenever the corresponding classical event horizon exists, the limit $\omega_{\mathrm{eff}}\to0$ recovers the classical Hawking temperature,
\begin{equation}\label{TH_classical}
    T_{\mathrm{H}}^{(0)}=
    \frac{1}{4\pi r_0}
    \left(
    1-\frac{Q^2}{r_0^2}
    +2\lambda Q^2r_0
    \right),
\end{equation}
where $r_0$ denotes the classical event-horizon radius satisfying $f(r_0)=0$. This result agrees with that obtained in Ref.~\cite{AraujoFilho:2024xhm}.

A degenerate horizon satisfies
\begin{equation}
    f_{\mathrm{C}}(r_e)=0,
    \qquad
    f_{\mathrm{C}}'(r_e)=0.
\end{equation}
These conditions are equivalent to
\begin{align}
    f(r_e)+\omega_{\mathrm{eff}}\sqrt{K(r_e)}&=0,
    \\
    f'(r_e)+
    \frac{\omega_{\mathrm{eff}}K'(r_e)}
    {2\sqrt{K(r_e)}}&=0.
\end{align}
Eliminating $\omega_{\mathrm{eff}}$ between these equations yields
\begin{equation}\label{extremality_C}
    f'(r_e)
    -\frac{f(r_e)K'(r_e)}
    {2K(r_e)}=0,
\end{equation}
which, together with the horizon condition and the admissible parameter range, determines the extremal configurations. As established in our analysis of the horizon structure, these configurations may correspond to the merger of the inner and event horizons or of the event and cosmological horizons. In both cases, the Hawking temperature vanishes in the Killing normalization adopted here. We therefore restrict our numerical analysis to the event-horizon branch within the three-horizon region.

Motivated by thermodynamic consistency considerations in RG-improved black holes \cite{Chen:2022xjk,Chen:2026qic}, we adopt an effective first-law relation
\begin{equation}\label{firstlaw_C_eff}
    dM_{\mathrm C}=T^{(\mathrm C)}_{\mathrm H}dS^{(\mathrm C)}_{\mathrm{eff}},
\end{equation}
with $Q$, $\lambda$, and $\omega_{\mathrm{eff}}$ held fixed. Here, the mass parameter $M_{\mathrm C}$ is taken as the effective energy. This relation defines an effective entropy along each fixed-parameter family of solutions. A Wald entropy would require a covariant effective action.

Using the mass-horizon relation in Eq.~\eqref{mass_C_thermo} and differentiating the horizon condition in Eq. \eqref{horizonC_thermo}, we obtain
\begin{equation}\label{entropy_derivative_C}
    \frac{dS^{(\mathrm C)}_{\mathrm{eff}}}{dr_h}
    =\frac{1}{T^{(\mathrm C)}_{\mathrm H}}\frac{dM_{\mathrm C}}{dr_h}
    =\frac{2\pi r_h\left[1+\omega_{\mathrm{eff}}\sqrt{K(r_h)}\, \right]}
    {D_{\mathrm C}(r_h)},
\end{equation}
where
\begin{equation}\label{entropy_factor_C}
    D_{\mathrm C}(r_h) = 1-\frac{24\omega_{\mathrm{eff}}(M_{\mathrm C}r_h-Q^2)}
    {r_h^6\sqrt{K(r_h)}}.
\end{equation}
All quantities are evaluated at $M=M_{\mathrm C}(r_h)$. The factor $ D_{\mathrm C}$ arises from the explicit dependence of the Kretschmann scalar on the mass parameter and accounts for an additional contribution to the effective entropy associated with our scale identification.

In the classical limit, $\omega_{\mathrm{eff}}\to0$, Eq.~\eqref{entropy_derivative_C} reduces to $dS^{(\mathrm C)}_{\mathrm{eff}}/dr_h=2\pi r_h$, recovering the Bekenstein-Hawking area law up to an integration constant. To quantify the deviations from this limit without specifying the integration constant, we introduce the dimensionless ratio
\begin{equation}\label{entropy_ratio_C}
   \mathcal R_{\mathrm C}(r_h)
    \equiv
    \frac{dS^{(\mathrm C)}_{\mathrm{eff}}/dr_h}
    {dS_{\mathrm{BH}}/dr_h}
    = \frac{1+\omega_{\mathrm{eff}}\sqrt{K(r_h)}}
    {D_{\mathrm C}(r_h)},
\end{equation}
where $S_{\mathrm{BH}}=\pi r_h^2$. By construction, $\mathcal R_{\mathrm C}\to1$ in the classical limit. Moreover, since the horizon area is $A_h=4\pi r_h^2$ and $S_{\mathrm{BH}}=A_h/4$, the ratio $\mathcal R_{\mathrm C}$ can equivalently be expressed as
\begin{equation}\label{entropy_area_ratio_C}
    \mathcal R_{\mathrm C}
    =\frac{dS^{(\mathrm C)}_{\mathrm{eff}}}{dS_{\mathrm{BH}}}
    =4\frac{dS^{(\mathrm C)}_{\mathrm{eff}}}{dA_h}.
\end{equation}
Thus, $\mathcal R_{\mathrm C}$ measures the effective correction to the rate of entropy variation with the horizon area, relative to the classical area law.

\begin{figure}[t]
    \centering
\includegraphics[width=1\textwidth]{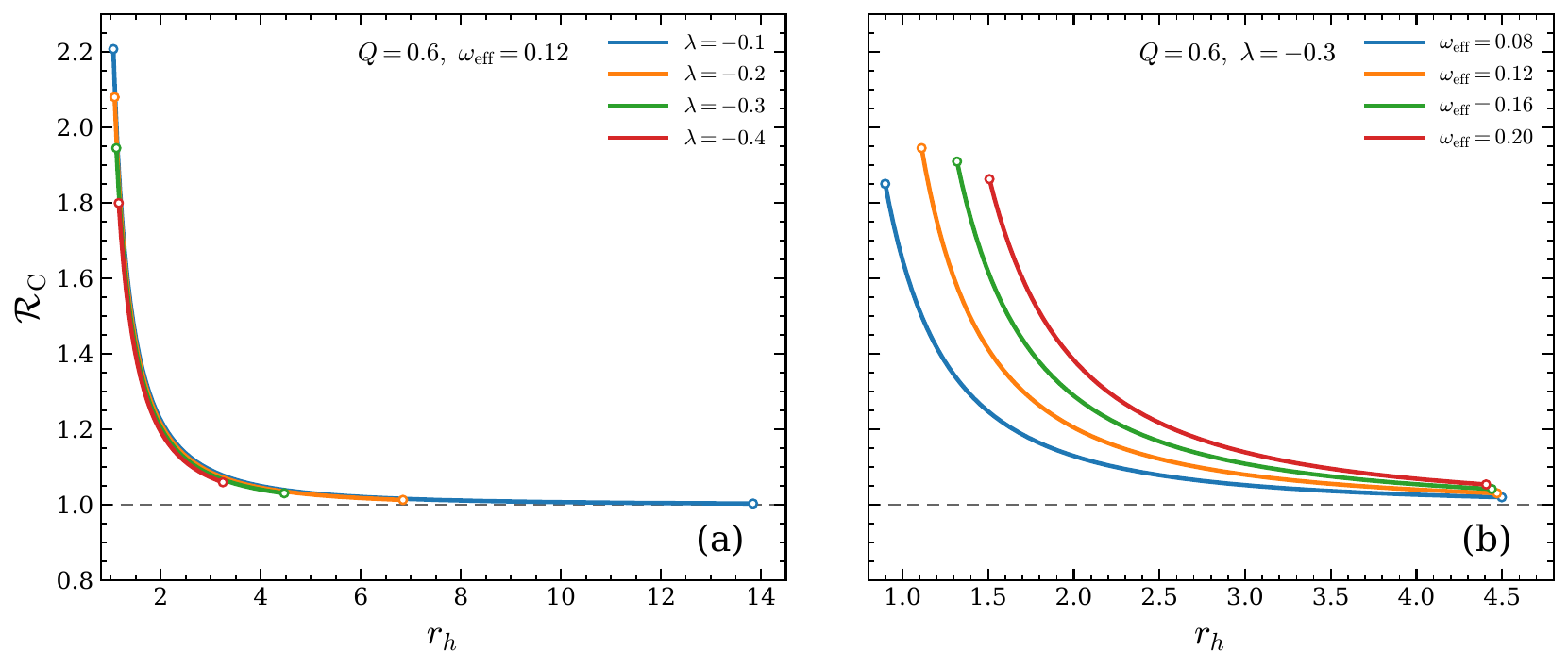}
\caption{\justifying Effective entropy-derivative ratio $\mathcal R_{\mathrm C}$ as a function of the event-horizon radius $r_h$ in scheme C, with $Q=0.6$. Panel (a) varies $\lambda$ at fixed $\omega_{\mathrm{eff}}=0.12$, whereas panel (b) varies $\omega_{\mathrm{eff}}$ at fixed $\lambda=-0.3$. Open circles mark limiting degenerate configurations, and the horizontal dashed line denotes the classical area-law value $\mathcal R_{\mathrm C}=1$.}
\label{fig_razao_entropia_C_vs_rh_painel}
\end{figure}

Figure~\ref{fig_razao_entropia_C_vs_rh_painel} illustrates the behavior of $\mathcal R_{\mathrm C}$ as a function of the event-horizon radius for different values of $\lambda$ and $\omega_{\mathrm{eff}}$. In both panels, the ratio remains greater than unity and decreases monotonically with $r_h$, approaching the classical area-law value as the horizon radius increases. As shown in panel (a), more negative values of $\lambda$ slightly reduce $\mathcal R_{\mathrm C}$ at a given radius and considerably narrow the admissible range of $r_h$. In contrast, panel (b) shows that increasing $\omega_{\mathrm{eff}}$ enhances the deviation from the classical result at fixed $r_h$, while shifting the lower boundary of the event-horizon branch toward larger radii. No divergences are observed within the physical domain, consistently with the positivity of $D_{\mathrm C}$.

We next calculate the heat capacity at fixed $Q$, $\lambda$, and $\omega_{\mathrm{eff}}$. Using the effective first law, it is defined as
\begin{equation}\label{heat_capacity_C}
    C_{\mathrm C}
    =T^{(\mathrm C)}_{\mathrm H}
    \left(\frac{\partial S^{(\mathrm C)}_{\mathrm{eff}}}{\partial T^{(\mathrm C)}_{\mathrm H}}\right)_{Q,\lambda,\omega_{\mathrm{eff}}}
    =\frac{dM_{\mathrm C}/dr_h}{dT^{(\mathrm C)}_{\mathrm H}/dr_h},
\end{equation}
where both $M_{\mathrm C}$ and $T^{(\mathrm C)}_{\mathrm H}$ are evaluated along the event-horizon branch. Using Eq.~\eqref{entropy_derivative_C}, we can equivalently write
\begin{equation}\label{heat_capacity_C_explicit}
    C_{\mathrm C}
    =\frac{2\pi r_h T^{(\mathrm C)}_{\mathrm H}}{D_{\mathrm C}(r_h)}
    \frac{1+\omega_{\mathrm{eff}}\sqrt{K(r_h)}}{dT^{(\mathrm C)}_{\mathrm H}/dr_h}.
\end{equation}
At extrema of the Hawking temperature, divergences may occur in $C_{\mathrm C}$, provided that $dM_{\mathrm C}/dr_h$ remains nonzero.

\begin{figure}[t]
    \centering
\includegraphics[width=1\textwidth]{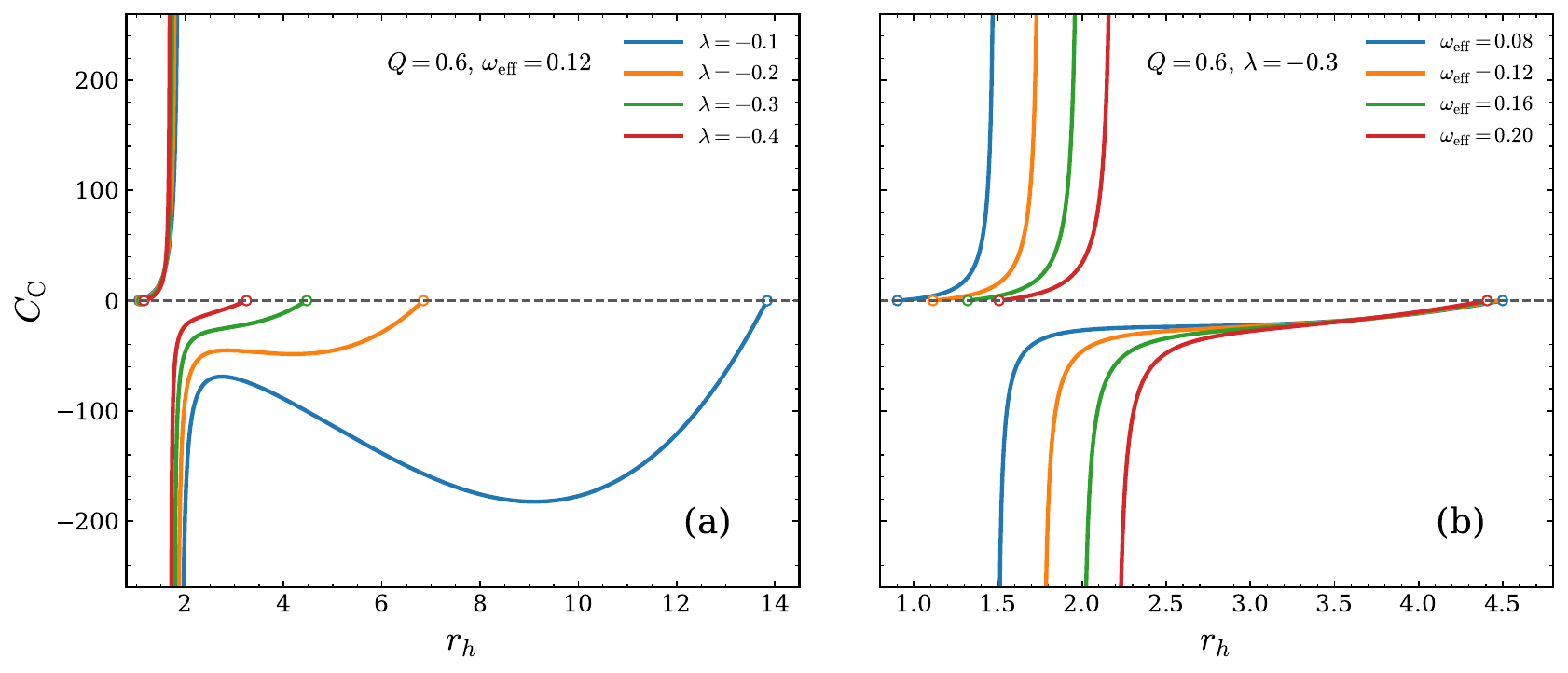}
\caption{\justifying Heat capacity $C_{\mathrm C}$ as a function of the event-horizon radius $r_h$ in scheme C, with $Q=0.6$. Panel (a) varies $\lambda$ at fixed $\omega_{\mathrm{eff}}=0.12$, whereas panel (b) varies $\omega_{\mathrm{eff}}$ at fixed $\lambda=-0.3$. The curves are restricted to admissible event-horizon branches. Open circles indicate limiting degenerate configurations.}
\label{fig_capacidade_termica_C_vs_rh_painel}
\end{figure}

Figure~\ref{fig_capacidade_termica_C_vs_rh_painel} plots the heat capacity $C_{\mathrm C}$ as a function of the event-horizon radius for different values of $\lambda$ and $\omega_{\mathrm{eff}}$. In both panels, the heat capacity is positive for smaller horizon radii and becomes negative after passing through a divergence associated with the maximum of the Hawking temperature. These regions correspond to locally stable and unstable thermal responses, respectively, under fixed-charge canonical conditions. As shown in panel (a), more negative values of $\lambda$ shift the divergence toward smaller radii, whereas panel (b) shows that increasing $\omega_{\mathrm{eff}}$ shifts it toward larger radii. The divergences mark a change in local thermal response; a phase-transition analysis would also need to account for the cosmological horizon.

\subsection{Thermodynamics in scheme B}
\label{subsec_thermodynamics_B}

For scheme B, the corresponding metric function is
\begin{equation}\label{fB_thermo}
    f_{\mathrm B}(r)=
    \frac{f(r)+\Xi_{\mathrm B}(r)-1}{\Xi_{\mathrm B}(r)},
\end{equation}
where
\begin{equation}\label{Xi_B_thermo}
    \Xi_{\mathrm B}(r)=
    \frac{\omega_{\mathrm{eff}}}{2}\sqrt{K(r)}
    +\sqrt{1+\frac{\omega_{\mathrm{eff}}^2}{4}K(r)}.
\end{equation}
The event-horizon condition therefore becomes
\begin{equation}\label{horizonB_thermo}
    f(r_h)+\Xi_{\mathrm B}(r_h)-1=0,
\end{equation}
which determines the mass parameter as a function of the event-horizon radius,
\begin{equation}\label{mass_B_thermo}
    M=M_{\mathrm B}(r_h;Q,\lambda,\omega_{\mathrm{eff}}).
\end{equation}

\begin{figure}[t]
    \centering
\includegraphics[width=1\textwidth]{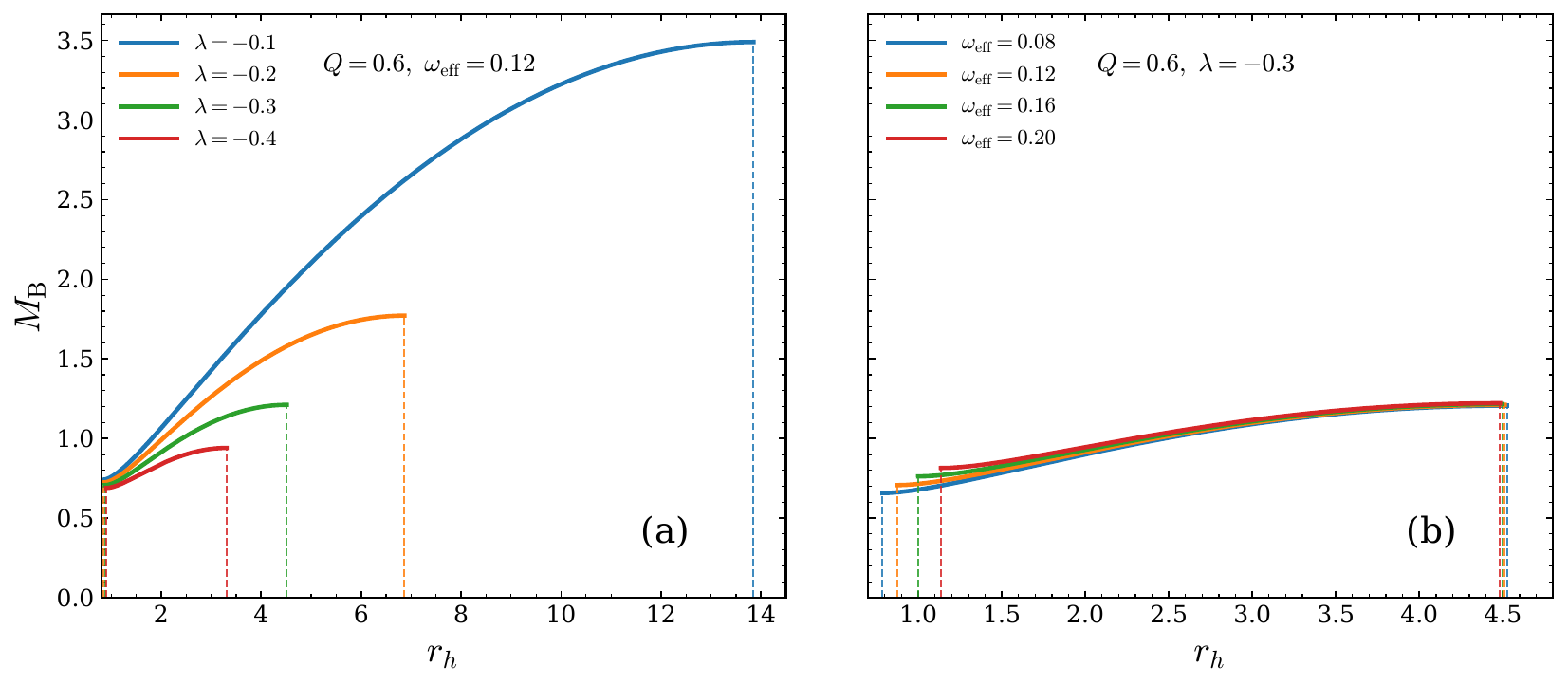}
\caption{\justifying Mass parameter $M_{\mathrm B}$ as a function of the event-horizon radius $r_h$ in scheme B, with $Q=0.6$. Panel (a) varies $\lambda$ at fixed $\omega_{\mathrm{eff}}=0.12$, whereas panel (b) varies $\omega_{\mathrm{eff}}$ at fixed $\lambda=-0.3$. The curves follow the admissible event-horizon branches, and vertical dashed lines mark their limiting degenerate configurations.}
\label{fig_massa_Mb_vs_rh_painel}
\end{figure}

The corresponding Hawking temperature is obtained from the surface gravity,
\begin{equation}\label{temperature_B_thermo}
    T_{\mathrm H}^{(\mathrm B)}
    =\frac{f_{\mathrm B}'(r_h)}{4\pi}
    =\frac{f'(r_h)+\Xi_{\mathrm B}'(r_h)}
    {4\pi\Xi_{\mathrm B}(r_h)},
\end{equation}
where the derivatives are evaluated at fixed $M$, $Q$, $\lambda$, and $\omega_{\mathrm{eff}}$, before substituting $M=M_{\mathrm B}(r_h)$. In the classical limit, $\omega_{\mathrm{eff}}\to0$, Eq.~\eqref{temperature_B_thermo} recovers the Hawking temperature of the underlying NLE solution. We use the same parameter choices as in scheme C. Figure~\ref{fig_massa_Mb_vs_rh_painel} shows that $M_{\mathrm B}$ increases monotonically with $r_h$ along the physically admissible event-horizon branches. Panel (a) reveals that more negative values of $\lambda$ reduce the mass at fixed horizon radius and substantially narrow the admissible interval, whereas panel (b) shows that increasing $\omega_{\mathrm{eff}}$ raises the mass and shifts the lower endpoint toward larger radii. Although these trends are qualitatively similar to those found in scheme C, scheme B generally yields smaller mass parameters at the same $r_h$ and admits a broader range of physical configurations, particularly near the inner-event extremal limit. 

\begin{figure}[t]
    \centering
\includegraphics[width=1\textwidth]{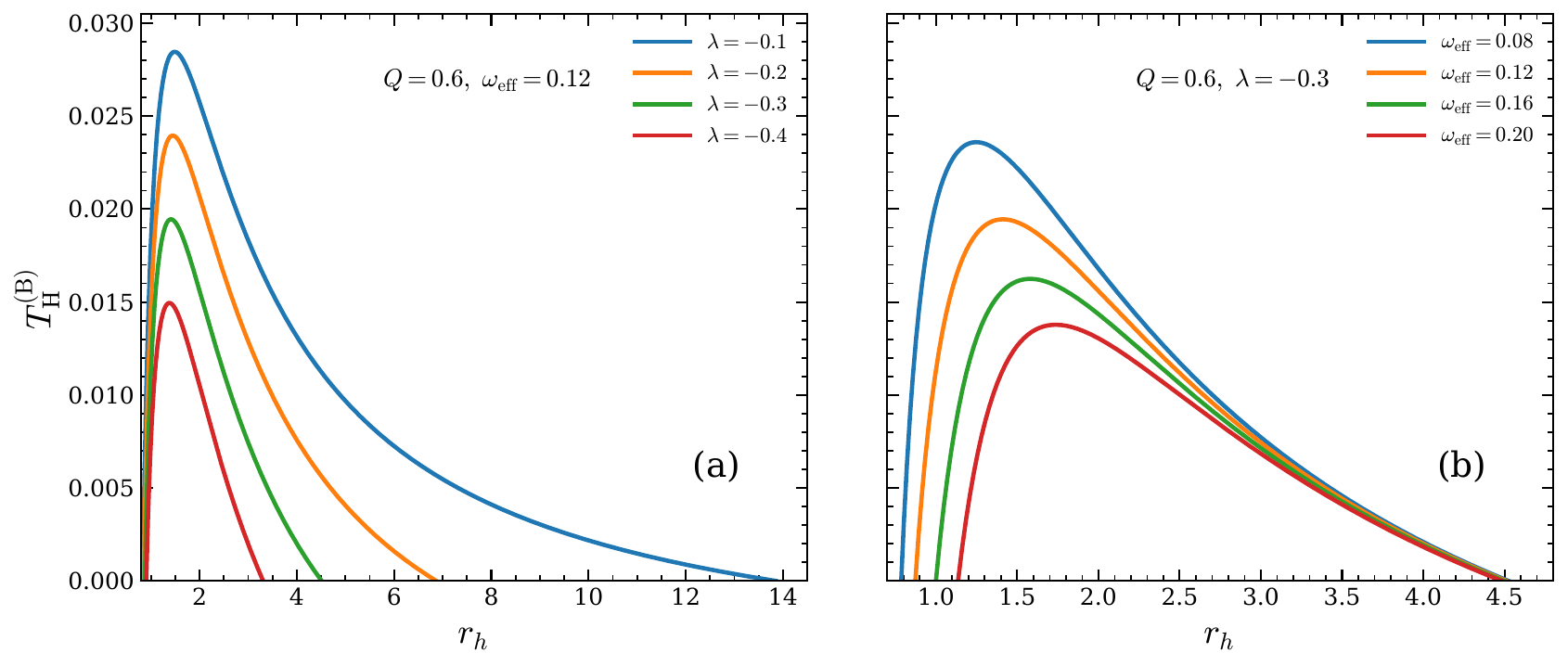}
\caption{\justifying Hawking temperature $T_{\mathrm H}^{(\mathrm B)}$ as a function of the event-horizon radius $r_h$ in scheme B, with $Q=0.6$. Panel (a) varies $\lambda$ at fixed $\omega_{\mathrm{eff}}=0.12$, whereas panel (b) varies $\omega_{\mathrm{eff}}$ at fixed $\lambda=-0.3$. The curves are restricted to the admissible event-horizon branches.}
\label{fig_temperatura_hawking_B_vs_rh_painel}
\end{figure}

Figure~\ref{fig_temperatura_hawking_B_vs_rh_painel} displays the Hawking temperature as a function of the event-horizon radius. As in scheme C, the temperature vanishes at the two endpoints of each physical branch, corresponding to the limiting degenerate configurations, and reaches a single maximum at an intermediate radius. Panel (a) shows that more negative values of $\lambda$ reduce the temperature at fixed $r_h$, shift the maximum toward smaller radii, and considerably narrow the admissible range of the event-horizon branch. Panel (b), in turn, shows that increasing $\omega_{\mathrm{eff}}$ lowers the temperature and moves its maximum toward larger radii, while also shifting the lower boundary of the branch to larger $r_h$. Compared with scheme C, scheme B generally yields higher temperatures and allows the event-horizon branch to extend to smaller radii for the same values of $Q$, $\lambda$, and $\omega_{\mathrm{eff}}$. 

Identifying $M_{\mathrm B}$ with an effective energy and keeping $Q$, $\lambda$, and $\omega_{\mathrm{eff}}$ fixed, we obtain
\begin{equation}\label{entropy_ratio_B}
    \mathcal R_{\mathrm B}(r_h)
    \equiv
    \frac{dS_{\mathrm{eff}}^{(\mathrm B)}/dr_h}
    {dS_{\mathrm{BH}}/dr_h}
    =
    \frac{\Xi_{\mathrm B}(r_h)}
    {D_{\mathrm B}(r_h)},
\end{equation}
where
\begin{equation}\label{entropy_factor_B}
    D_{\mathrm B}(r_h)
    =
    1-\frac{\omega_{\mathrm{eff}}r_h\Xi_{\mathrm B}(r_h)}
    {8\sqrt{K(r_h)}
    \sqrt{1+\omega_{\mathrm{eff}}^2K(r_h)/4}}
    \left.\frac{\partial K}{\partial M}\right|_{r_h}.
\end{equation}
All quantities are evaluated at $M=M_{\mathrm B}(r_h)$. As in scheme C, the factor $D_{\mathrm B}$ accounts for the explicit mass dependence of the Kretschmann scalar entering the scale identification. In the classical limit, $\omega_{\mathrm{eff}}\to0$, we recover $\mathcal R_{\mathrm B}\to1$. This ratio therefore characterizes the effective modification of the entropy variation with the horizon area, allowing a direct comparison between the two RG-improvement schemes without specifying an integration constant.

\begin{figure}[t]
    \centering
\includegraphics[width=1\textwidth]{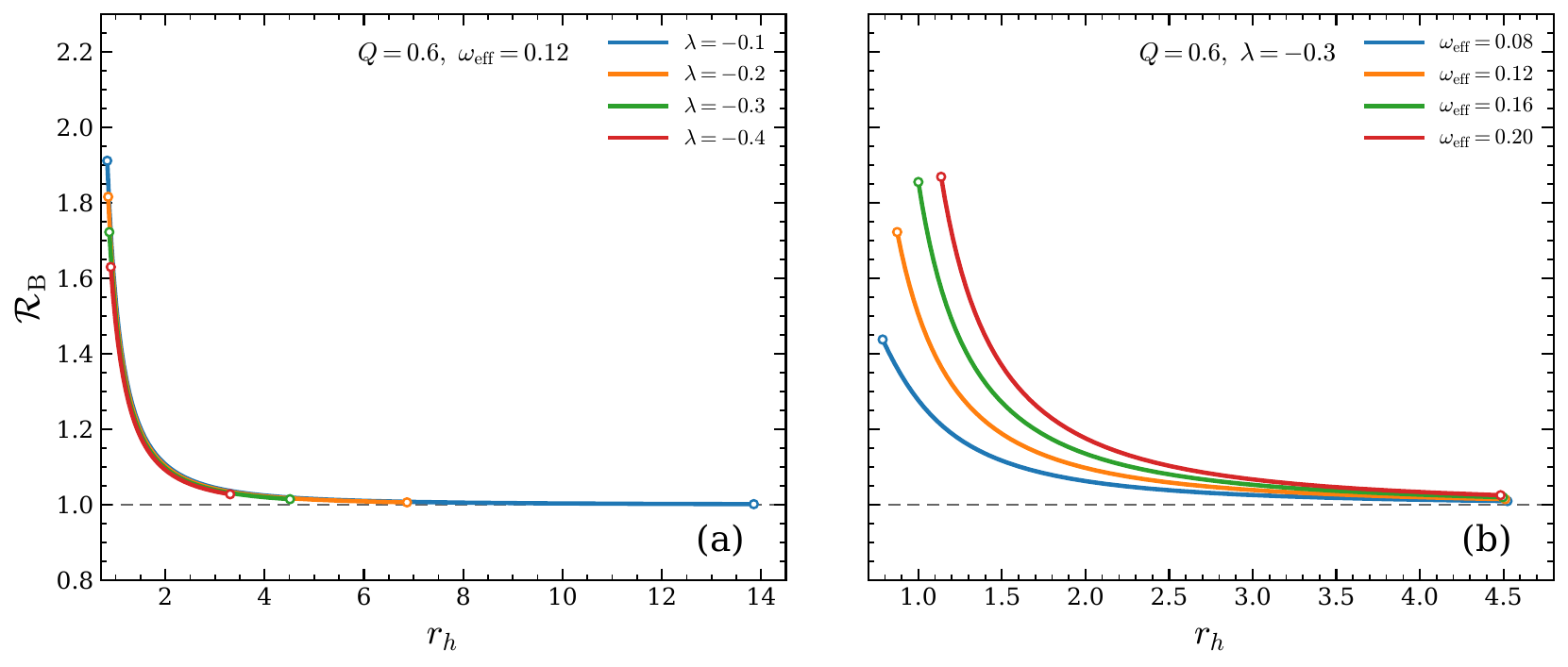}
\caption{\justifying Effective entropy-derivative ratio $\mathcal R_{\mathrm B}$ as a function of the event-horizon radius $r_h$ in scheme B, with $Q=0.6$. Panel (a) varies $\lambda$ at fixed $\omega_{\mathrm{eff}}=0.12$, whereas panel (b) varies $\omega_{\mathrm{eff}}$ at fixed $\lambda=-0.3$. Open circles mark limiting degenerate configurations, and the horizontal dashed line denotes the classical area-law value $\mathcal R_{\mathrm B}=1$.}
\label{fig_razao_entropia_B_vs_rh_painel}
\end{figure}

Figure~\ref{fig_razao_entropia_B_vs_rh_painel} plots $\mathcal R_{\mathrm B}$ as a function of the event-horizon radius for different values of $\lambda$ and $\omega_{\mathrm{eff}}$. As in scheme C, the ratio remains above unity and decreases monotonically with $r_h$, approaching the classical area-law value at larger radii. Panel (a) shows that more negative values of $\lambda$ slightly reduce $\mathcal R_{\mathrm B}$ at fixed $r_h$ and narrow the admissible range of horizon radii, whereas panel (b) indicates that increasing $\omega_{\mathrm{eff}}$ enhances the deviation from the classical result and shifts the lower boundary toward larger radii. Furthermore, $D_{\mathrm B}$ remains positive throughout the physical branches, ensuring that the effective entropy derivative is positive and free of divergences. Compared with scheme C, scheme B yields smaller values of the entropy ratio for the same parameters and horizon radius within their common admissible domain. 

Keeping $Q$, $\lambda$, and $\omega_{\mathrm{eff}}$ fixed, we define
\begin{equation}\label{heat_capacity_B}
    C_{\mathrm B}
    =T_{\mathrm H}^{(\mathrm B)}
    \left(\frac{\partial S_{\mathrm{eff}}^{(\mathrm B)}}{\partial T_{\mathrm H}^{(\mathrm B)}}\right)_{Q,\lambda,\omega_{\mathrm{eff}}}
    =\frac{dM_{\mathrm B}/dr_h}{dT_{\mathrm H}^{(\mathrm B)}/dr_h}.
\end{equation}
In this way, 
\begin{equation}\label{heat_capacity_B_explicit}
    C_{\mathrm B}
    =\frac{2\pi r_h T_{\mathrm H}^{(\mathrm B)}\Xi_{\mathrm B}(r_h)}
    {D_{\mathrm B}(r_h)}
    \left(\frac{dT_{\mathrm H}^{(\mathrm B)}}{dr_h}\right)^{-1},
\end{equation}
where the derivatives are evaluated along the event-horizon branch, with $M=M_{\mathrm B}(r_h)$.

\begin{figure}[t]
    \centering
\includegraphics[width=1\textwidth]{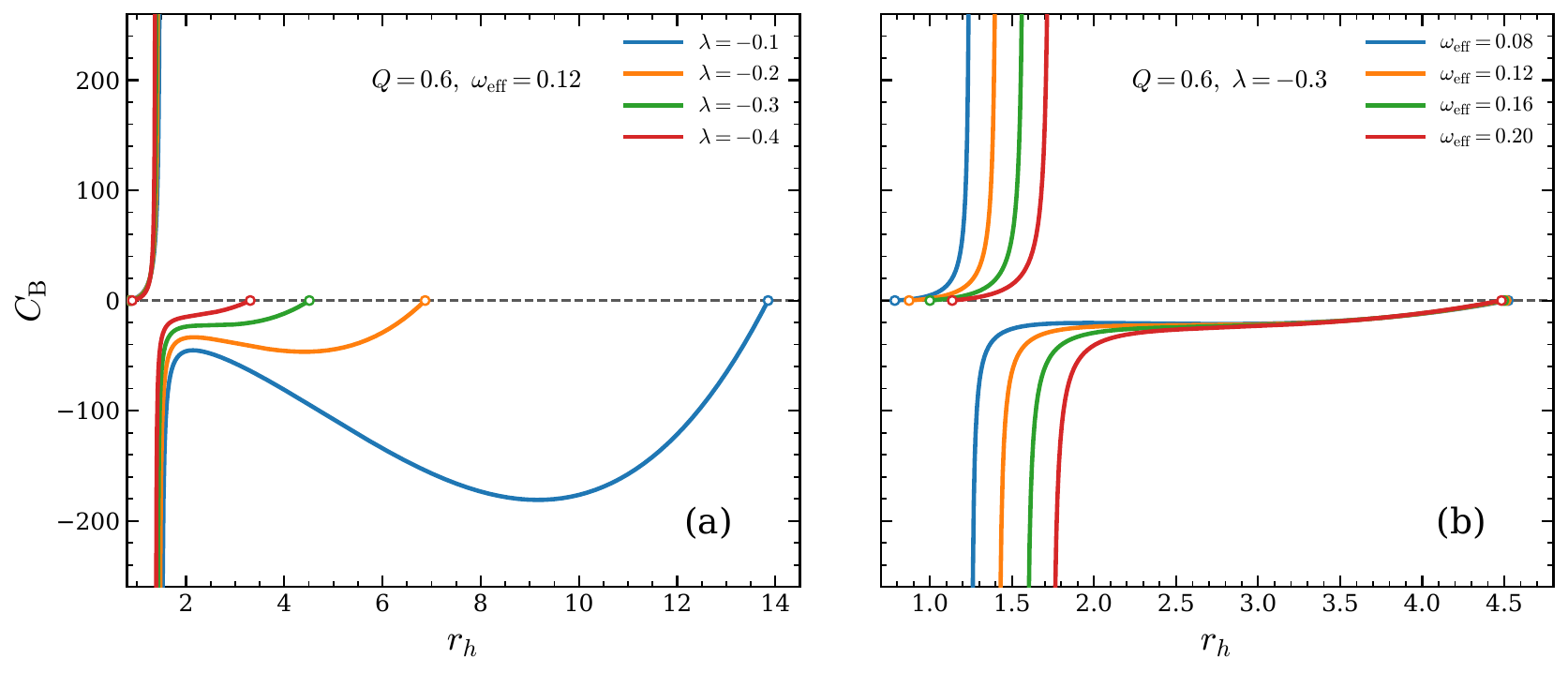}
\caption{\justifying Heat capacity $C_{\mathrm B}$ as a function of the event-horizon radius $r_h$ in scheme B, with $Q=0.6$. Panel (a) varies $\lambda$ at fixed $\omega_{\mathrm{eff}}=0.12$, whereas panel (b) varies $\omega_{\mathrm{eff}}$ at fixed $\lambda=-0.3$. The curves are restricted to admissible event-horizon branches. Open circles indicate limiting degenerate configurations.}
\label{fig_capacidade_termica_B_vs_rh_painel}
\end{figure}

Figure~\ref{fig_capacidade_termica_B_vs_rh_painel} illustrates the heat capacity $C_{\mathrm B}$ as a function of the event-horizon radius for different values of $\lambda$ and $\omega_{\mathrm{eff}}$. As in scheme C, the heat capacity is positive for smaller horizon radii and becomes negative after a divergence associated with the maximum of the Hawking temperature. These branches again correspond to locally stable and unstable thermal responses at fixed charge, respectively. Panel (a) shows that more negative values of $\lambda$ shift the divergence toward smaller radii and narrow the admissible range of $r_h$, whereas panel (b) indicates that increasing $\omega_{\mathrm{eff}}$ moves the divergence toward larger radii. Compared with scheme C, the divergences occur at smaller horizon radii for the same parameter values, indicating that the choice of RG-improvement prescription modifies the boundary between the two thermal-response regimes.

\subsection{Effective Thermodynamic Topology}

To classify the thermodynamic branches topologically, we identify the isolated zeros of an auxiliary vector field associated with a generalized off-shell free energy and compute their winding numbers \cite{Wei:2022dzw,Wei:2024gfz,Wu:2024asq}.

For each RG-improvement scheme, $i=\mathrm{C},\mathrm{B}$, we introduce the generalized effective free energy
\begin{equation}\label{eq:free_energy_topology}
    \mathcal{F}_i(r_h,\tau)
    =M_i(r_h)-\frac{S_{\mathrm{eff}}^{(i)}(r_h)}{\tau},
\end{equation}
where $\tau^{-1}$ is an auxiliary temperature parameter, and $Q$, $\lambda$, and $\omega_{\mathrm{eff}}$ are held fixed. Introducing an angular coordinate $\Theta\in(0,\pi)$, the associated vector field is defined by
\begin{equation}\label{eq:vector_field_topology}
    \boldsymbol{\phi}_i=
    \left(
    \frac{\partial\mathcal{F}_i}{\partial r_h},
    -\cot\Theta\,\csc\Theta
    \right).
\end{equation}
The zeros of $\boldsymbol{\phi}_i$ characterize the stationary configurations of the generalized effective free energy.

Using the defining relation $M_i'(r_h)=T_H^{(i)}(r_h)S_{\mathrm{eff}}^{(i)\prime}(r_h)$, the radial component of the auxiliary vector field becomes
\begin{equation}\label{eq:radial_field_topology}
    \phi_i^{r_h}
    =
    S_{\mathrm{eff}}^{(i)\prime}(r_h)
    \left[T_H^{(i)}(r_h)-\frac{1}{\tau}\right].
\end{equation}
As established in the thermodynamic analysis, $S_{\mathrm{eff}}^{(i)\prime}(r_h)>0$ along the physical branches considered. Consequently, the zeros of $\boldsymbol{\phi}_i$ are determined by
\begin{equation}\label{eq:defect_condition_topology}
    T_H^{(i)}(r_h)=\tau^{-1},
    \qquad
    \Theta=\frac{\pi}{2}.
\end{equation}
Thus, the topological defects correspond to the intersections of the Hawking-temperature curve with a horizontal line defined by the auxiliary temperature $\tau^{-1}$.

The winding number associated with each isolated, nondegenerate defect is determined by the sign of the Jacobian of the vector field. Since $\partial_\Theta\phi_i^\Theta|_{\Theta=\pi/2}=1$, Eq.~\eqref{eq:radial_field_topology} yields
\begin{equation}\label{eq:winding_topology}
    w_i
    =
    \operatorname{sign}
    \left[
    S_{\mathrm{eff}}^{(i)\prime}(r_h^\star)
    T_H^{(i)\prime}(r_h^\star)
    \right]
    =
    \operatorname{sign}
    \left[T_H^{(i)\prime}(r_h^\star)\right],
\end{equation}
where $r_h^\star$ denotes the location of a defect. Therefore, defects on increasing branches of the Hawking temperature carry $w_i=+1$, whereas those on decreasing branches carry $w_i=-1$.

As established in the thermodynamic analysis, the Hawking temperature of both schemes vanishes at the boundaries of the physical branch and exhibits a single maximum, $T_{\max}^{(i)}$, in the intermediate region. Consequently, for an auxiliary temperature satisfying $0<\tau^{-1}<T_{\max}^{(i)}$, Eq.~\eqref{eq:defect_condition_topology} admits two distinct solutions, $r_{h,1}^{(i)}<r_{h,2}^{(i)}$. The first defect lies on the increasing branch of the Hawking temperature and carries winding number $w_{i,1}=+1$, whereas the second lies on the decreasing branch and carries $w_{i,2}=-1$. The total topological charge is therefore
\begin{equation}\label{eq:topological_charge}
    W_i=\sum_{a=1}^{2}w_{i,a}=(+1)+(-1)=0.
\end{equation}
This defect structure places both solutions in the $W^{0+}$ topological class within the parameter region investigated.

\begin{figure}[t]
    \centering
\includegraphics[width=\textwidth]{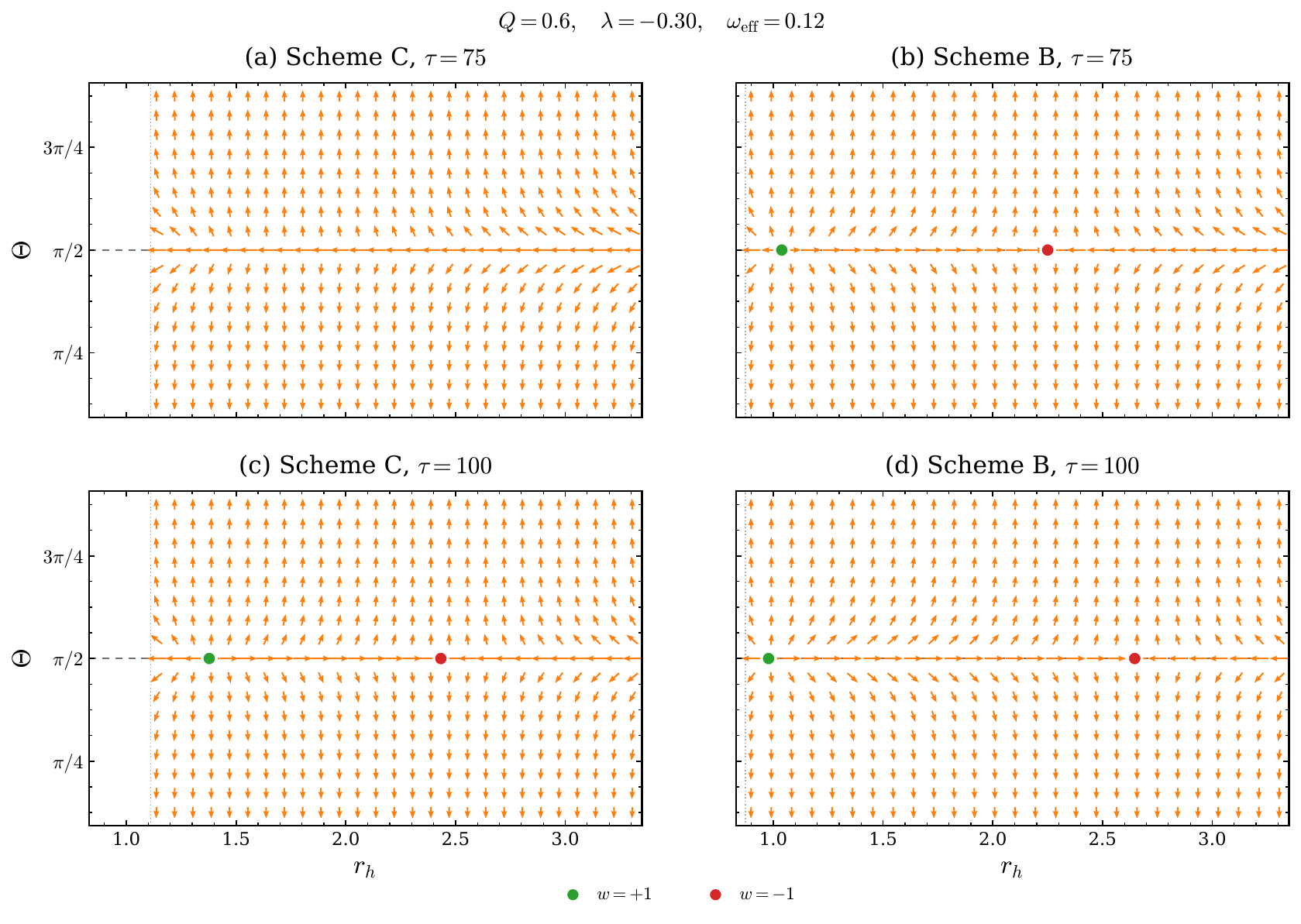}
\caption{\justifying Normalized auxiliary vector fields in the $(r_h,\Theta)$ plane for schemes C (left panels) and B (right panels), with $Q=0.6$, $\lambda=-0.30$, and $\omega_{\mathrm{eff}}=0.12$. The upper panels correspond to $\tau=75$, while the lower panels correspond to $\tau=100$. Green and red markers indicate thermodynamic defects with winding numbers $w=+1$ and $w=-1$, respectively.}
\label{fig_painel_campo_vetorial_topologico_C_B}
\end{figure}

As $\tau^{-1}$ approaches $T_{\max}^{(i)}$ from below, the two defects merge into a degenerate zero of the auxiliary vector field. For $\tau^{-1}>T_{\max}^{(i)}$, no defects are present. To illustrate the differences in critical temperatures and defect locations, we consider $Q=0.6$, $\lambda=-0.30$, and $\omega_{\mathrm{eff}}=0.12$, for which the maximum Hawking temperatures are $T_{\max}^{(\mathrm{C})}\simeq0.012894$ and $T_{\max}^{(\mathrm{B})}\simeq0.019452$. The corresponding normalized auxiliary vector fields are displayed in Fig.~\ref{fig_painel_campo_vetorial_topologico_C_B}. For $\tau=75$, panels (a) and (b) show that scheme C exhibits no defects, whereas scheme B possesses two defects with opposite winding numbers. In contrast, for $\tau=100$, panels (c) and (d) reveal two defects in both schemes, with $w=+1$ on the smaller-radius branch and $w=-1$ on the larger-radius branch. Thus, despite the quantitative differences in the critical temperatures and defect locations, both prescriptions exhibit the same $W^{0+}$ topological classification within the parameter range investigated.

\section{Greybody factor bounds for a massless scalar field}
\label{sec:greybody}

The two RG-improved geometries can be probed independently of the explicit NLE Lagrangian. A neutral, massless, minimally coupled scalar test field $\Phi$ obeys the massless Klein-Gordon equation
\begin{equation}\label{eq:KG_scalar}
    \Box\Phi=0.
\end{equation}
For the static and spherically symmetric metric considered here, we introduce the decomposition
\begin{equation}\label{eq:scalar_decomposition}
    \Phi(t,r,\theta,\varphi)
    =\frac{\Psi_i(r)}{r}Y_{\ell m}(\theta,\varphi)e^{-i\Omega t},
\end{equation}
where $i=\mathrm{C},\mathrm{B}$ labels the RG-improvement scheme, $\Omega$ is the frequency associated with the time coordinate $t$, and $\ell$ and $m$ are the angular quantum numbers. The radial equation then takes the Schr\"odinger-like form \cite{Boonserm2008,Gray2018}
\begin{equation}\label{eq:sch_greybody}
    \frac{d^2\Psi_i}{dr_*^2}
    +\left[\Omega^2-V_s^{(i)}(r)\right]\Psi_i=0,
\end{equation}
with the tortoise coordinate defined by
\begin{equation}\label{eq:tortoise_greybody}
    \frac{dr_*}{dr}=\frac{1}{f_i(r)}.
\end{equation}
The corresponding effective potential is
\begin{equation}\label{eq:Vs}
    V_s^{(i)}(r)
    =f_i(r)\left[
    \frac{\ell(\ell+1)}{r^2}
    +\frac{f_i'(r)}{r}
    \right].
\end{equation}
Thus, the two schemes share the same radial structure, while their distinct metric functions $f_{\mathrm C}(r)$ and $f_{\mathrm B}(r)$ determine the corresponding effective potentials and scalar transmission properties.

\begin{figure}[t]
    \centering
\includegraphics[width=\textwidth]{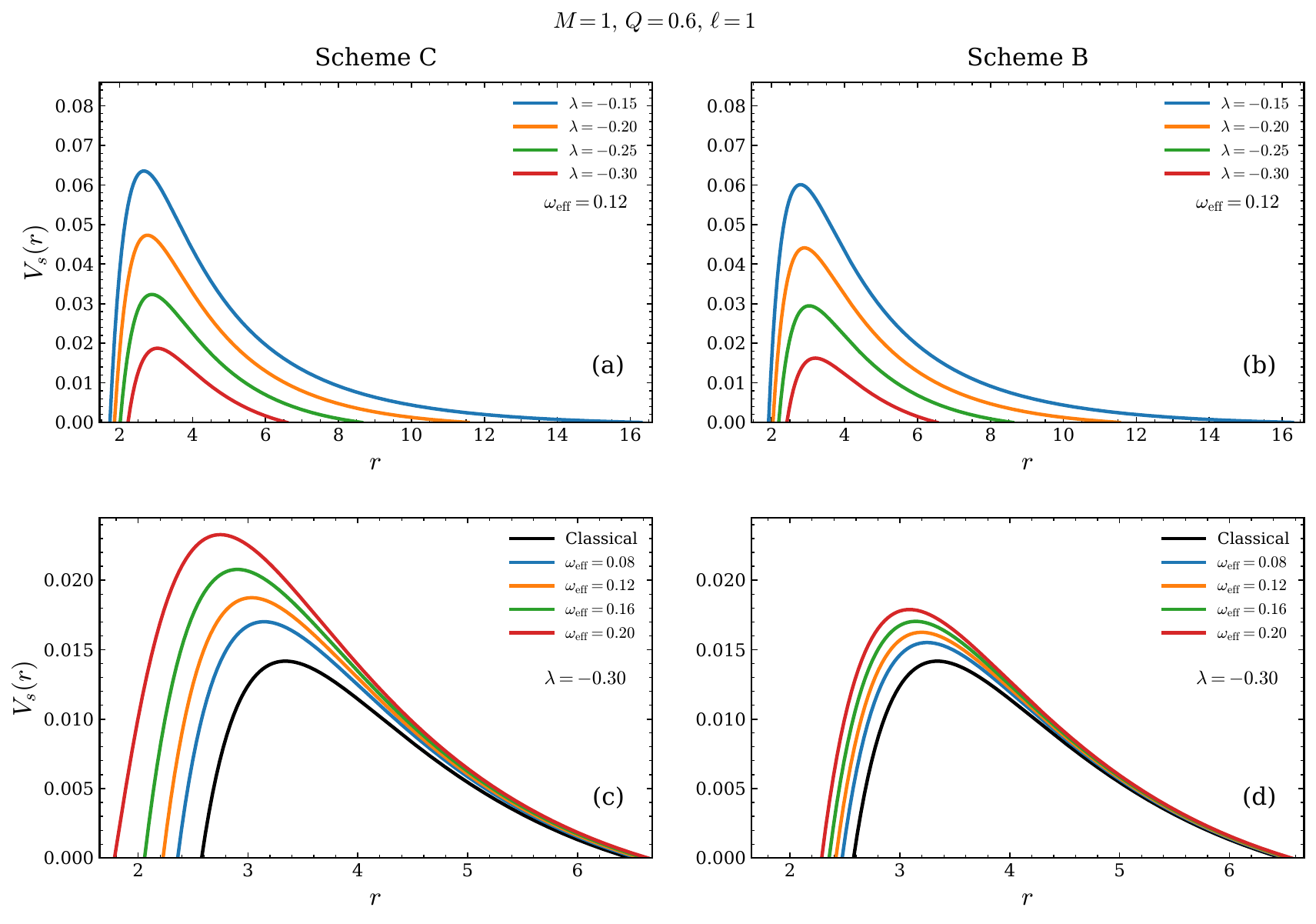}
\caption{\justifying Effective scalar potential $V_s^{(i)}(r)$ for a minimally coupled massless scalar field, with $M=1$, $Q=0.6$, and $\ell=1$. The left panels correspond to scheme C, while the right panels correspond to scheme B. Panels (a) and (b) show the dependence on $\lambda$ at fixed $\omega_{\mathrm{eff}}=0.12$, whereas panels (c) and (d) illustrate the dependence on $\omega_{\mathrm{eff}}$ at fixed $\lambda=-0.30$. The black curves represent the classical limit, $\omega_{\mathrm{eff}}=0$. All potentials are evaluated between the event and cosmological horizons.}
\label{fig_painel_potencial_escalar_C_B}
\end{figure}

Figure~\ref{fig_painel_potencial_escalar_C_B} illustrates the effective scalar potential for both RG-improvement schemes. In all cases, the potential forms a positive barrier between the event and cosmological horizons, vanishing at both boundaries. Panels (a) and (b) show that more negative values of $\lambda$ reduce the height of the potential barrier and shift its maximum toward larger radii, indicating a weakening of the effective scattering potential. Conversely, panels (c) and (d) reveal that increasing $\omega_{\mathrm{eff}}$ raises the barrier and shifts its maximum toward smaller radii. Although these trends are qualitatively similar in both schemes, the barrier heights are systematically larger in scheme C for the parameter values considered, indicating a stronger modification of the scalar potential than in scheme B. Both schemes recover the same classical potential when $\omega_{\mathrm{eff}}\to0$. The opposing trends in the potential barrier motivate a comparison of transmission bounds.

Since the configurations considered here possess three distinct positive horizons, the relevant scattering region is the static patch between the event and cosmological horizons,
\begin{equation}\label{eq:static_patch}
    r_h^{(i)}<r<r_c^{(i)},
\end{equation}
where $f_i(r)>0$. For nondegenerate horizons, the tortoise coordinate spans the entire real axis, satisfying
\begin{equation}\label{eq:tortoise_limits}
    r\to r_h^{(i)}
    \quad\Longrightarrow\quad
    r_*\to-\infty,
    \qquad
    r\to r_c^{(i)}
    \quad\Longrightarrow\quad
    r_*\to+\infty.
\end{equation}
Since the effective potential vanishes at both boundaries, the radial solutions asymptotically behave as plane waves, allowing the scalar transmission probability to be defined across the potential barrier.

Following the rigorous transmission-bound approach developed by Visser and Boonserm \cite{Visser1999,Boonserm2008}, a lower bound on the greybody factor can be written as
\begin{equation}\label{eq:greybody_general_bound}
    \Gamma_{\ell}^{(i)}(\Omega)
    \geq
    \operatorname{sech}^{2}
    \left[
    \frac{1}{2\Omega}
    \int_{-\infty}^{+\infty}
    \left|V_s^{(i)}(r_*)\right|dr_*
    \right],
\end{equation}
where $\Omega>0$. Using the definition of the tortoise coordinate and the scalar effective potential, we obtain
\begin{equation}\label{eq:greybody_scalar_general}
    \Gamma_{\ell}^{(i)}(\Omega)
    \geq
    \operatorname{sech}^{2}
    \left[
    \frac{1}{2\Omega}
    \int_{r_h^{(i)}}^{r_c^{(i)}}
    \left|
    \frac{\ell(\ell+1)}{r^2}
    +\frac{f_i'(r)}{r}
    \right|dr
    \right].
\end{equation}
In the following, we focus on the lowest nonzero multipole, $\ell=1$, and evaluate the corresponding bounds for both RG-improvement schemes.

\begin{figure}[t]
    \centering
\includegraphics[width=\textwidth]{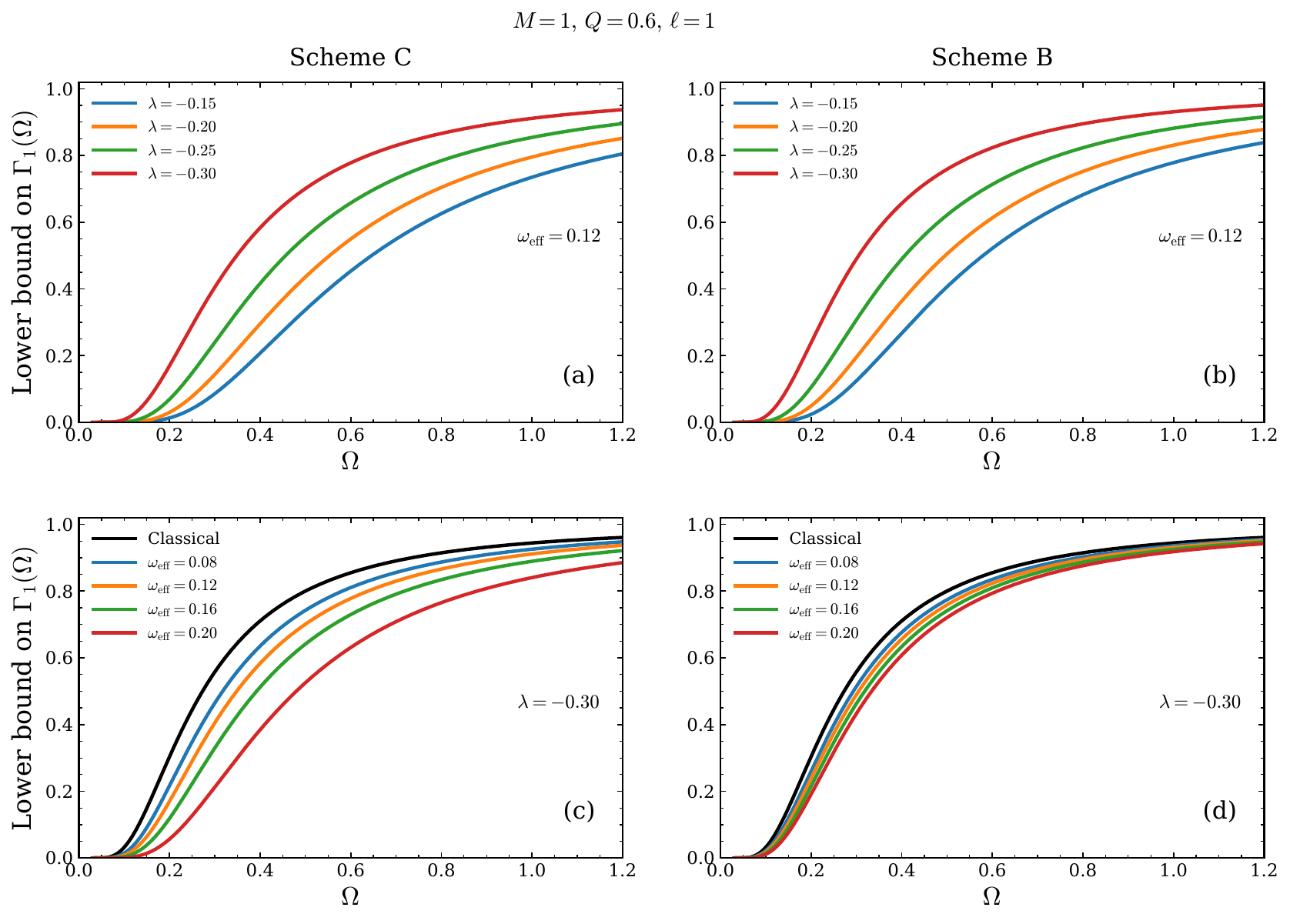}
\caption{\justifying Lower bounds on the greybody factors $\Gamma_1^{(i)}(\Omega)$ for a minimally coupled massless scalar field, with $M=1$, $Q=0.6$, and $\ell=1$. The left panels correspond to scheme C, while the right panels correspond to scheme B. Panels (a) and (b) show the dependence on $\lambda$ at fixed $\omega_{\mathrm{eff}}=0.12$, whereas panels (c) and (d) illustrate the dependence on $\omega_{\mathrm{eff}}$ at fixed $\lambda=-0.30$. The black curves indicate the classical limit, $\omega_{\mathrm{eff}}=0$.}
\label{fig_painel_lower_bound_C_B}
\end{figure}

For the parameter values considered in Fig.~\ref{fig_painel_potencial_escalar_C_B}, numerical evaluation confirms that
\begin{equation}\label{eq:positive_integrand}
    \frac{2}{r^2}+\frac{f_i'(r)}{r}>0,
\end{equation}
for both schemes in $r_h^{(i)}\leq r\leq r_c^{(i)}$. Therefore, the absolute value in Eq.~\eqref{eq:greybody_scalar_general} can be removed. Defining
\begin{equation}\label{eq:I_scalar}
    \mathcal I_i=
    \int_{r_h^{(i)}}^{r_c^{(i)}}
    \left[
    \frac{2}{r^2}+\frac{f_i'(r)}{r}
    \right]dr,
\end{equation}
the lower bound becomes
\begin{equation}\label{eq:greybody_scalar_bound}
    \Gamma_1^{(i)}(\Omega)
    \geq
    \operatorname{sech}^2
    \left(\frac{\mathcal I_i}{2\Omega}\right).
\end{equation}
Integrating by parts and using $f_i(r_h^{(i)})=f_i(r_c^{(i)})=0$, we obtain
\begin{equation}\label{eq:I_scalar_simplified}
    \mathcal I_i=
    2\left(
    \frac{1}{r_h^{(i)}}-\frac{1}{r_c^{(i)}}
    \right)
    +\int_{r_h^{(i)}}^{r_c^{(i)}}
    \frac{f_i(r)}{r^2}\,dr.
\end{equation}
Using the metric functions $f_i(r)$ and the corresponding horizon radii, we evaluate Eq.~\eqref{eq:I_scalar_simplified} numerically for both schemes. The resulting lower bounds on the scalar transmission probability are presented in Fig.~\ref{fig_painel_lower_bound_C_B}. As shown in panels (a) and (b), decreasing $\lambda$ enhances the lower bound on the scalar transmission probability for both RG-improvement schemes. This behavior is consistent with the reduction in the height of the effective potential barrier observed previously. In contrast, panels (c) and (d) show that increasing $\omega_{\mathrm{eff}}$ lowers the transmission bound, with a more pronounced effect in scheme C. For the same parameter values, scheme C systematically yields lower bounds than scheme B, reflecting the stronger modification of the scalar potential in the former prescription. All curves approach unity as the frequency increases, consistently with the expected high-frequency behavior of the transmission probability. The comparisons concern the lower bounds, rather than the ordering of the exact greybody factors.

\section{Geodesics and shadows}\label{sec:geodesics_shadows}

We complement the scalar transmission analysis in Sec.~\ref{sec:greybody} with a study of null geodesics and geometric shadows. We compare how the nonlinear electrodynamics parameter $\lambda$ and the quantum-gravitational parameter $\omega_{\mathrm{eff}}$ influence photon-sphere locations, critical impact parameters, and apparent shadow sizes in schemes C and B. Throughout this section, we trace null geodesics of the background metric rather than those of an NLE optical metric.

\subsection{Null geodesics}\label{subsec:null_geodesics}

The geodesic equations follow from the line element in Eq.~\eqref{lineelementnlern}, with the classical lapse function replaced by its RG-improved counterpart $f_i(r)$, defined in Eq.~\eqref{fcimproved}. Owing to spherical symmetry, the motion can be restricted to the equatorial plane, $\theta=\pi/2$, without loss of generality. The reduced geodesic Lagrangian is then
\begin{equation}
    2\mathcal{L}_i
    =-f_i(r)\dot{t}^{\,2}
    +\frac{\dot{r}^{\,2}}{f_i(r)}
    +r^2\dot{\phi}^{\,2},
    \label{eq:geo_asg_lagrangian}
\end{equation}
where an overdot denotes differentiation with respect to an affine parameter $\eta$. The Killing symmetries associated with time translations and rotations give rise to the conserved quantities
\begin{eqnarray}
 E&=&f_i(r)\dot{t}, \\
 L&=&r^2\dot{\phi},
 \label{eq:geo_asg_EL}
\end{eqnarray}
which are the photon energy and angular momentum defined with respect to the chosen stationary coordinates. Imposing the null condition $2\mathcal{L}_i=0$, the radial equation takes the form
\begin{equation}
 \dot{r}^{\,2}+V_{\mathrm{eff}}^{(i)}(r)=E^2,
 \label{eq:geo_asg_veff}
\end{equation}
with $V_{\mathrm{eff}}^{(i)}(r)=\frac{L^2}{r^2}\,f_i(r)$. Thus, the choice of RG trajectory enters directly through $f_i(r)$ and modifies the potential barrier governing photon capture and scattering. Introducing the impact parameter $b=L/E$, we obtain
\begin{equation}
 \frac{d\phi}{dr}=
 \pm\frac{b}{r^2}
 \left[1-\frac{b^2 f_i(r)}{r^2}\right]^{-1/2}.
 \label{eq:geo_asg_orbit}
\end{equation}
The sign depends on whether the radial motion is ingoing or outgoing. The turning point $r_{\mathrm{t}}$, when present, satisfies $b^2 f_i(r_{\mathrm{t}})/r_{\mathrm{t}}^2=1$. For numerical ray tracing, it is convenient to integrate the equivalent affine-parameter equations, which remain regular at a radial turning point:
\begin{eqnarray}
 \ddot r&=&L^2\left[\frac{f_i(r)}{r^3} -\frac{f_i'(r)}{2r^2}\right],\\
 \dot\phi&=&\frac{L}{r^2}.
 \label{eq:geo_asg_affine}
\end{eqnarray}

Circular photon orbits occur at stationary points of the null effective potential. For an unstable photon sphere at $r=r_{\mathrm{ph}}^{(i)}$, the conditions are
\begin{equation}
 r_{\mathrm{ph}}^{(i)}f_i'\bigl(r_{\mathrm{ph}}^{(i)}\bigr)
 -2f_i\bigl(r_{\mathrm{ph}}^{(i)}\bigr)=0,
 \qquad \text{and} \qquad
 \left.\frac{d^2 V_{\mathrm{eff}}^{(i)}}{dr^2}
 \right|_{r=r_{\mathrm{ph}}^{(i)}}<0.
 \label{eq:geo_asg_phsphere}
\end{equation}
The corresponding critical impact parameter is
\begin{equation}
 b_{\mathrm{c}}^{(i)}=
 \frac{r_{\mathrm{ph}}^{(i)}}
 {\sqrt{f_i\bigl(r_{\mathrm{ph}}^{(i)}\bigr)}}.
 \label{eq:geo_asg_bcritical}
\end{equation}
For rays launched inward from a static position outside the unstable photon sphere, $b<b_{\mathrm{c}}^{(i)}$ corresponds to capture by the black hole, whereas $b>b_{\mathrm{c}}^{(i)}$ allows a radial turning point and subsequent outward propagation. The critical case asymptotically approaches the unstable circular orbit.

For the three-horizon configurations considered here, stationary observers are restricted to the static region between the event and cosmological-type horizons, where $f_i(r)>0$. Accordingly, their radial positions must satisfy
\begin{equation}
    r_{\mathrm{h}}^{(i)}
    <r_{\mathrm{obs}}
    <r_{\mathrm{c}}^{(i)},
    \label{eq:geo_asg_observer_region}
\end{equation}
with $r_{\mathrm{h}}^{(i)}$ and $r_{\mathrm{c}}^{(i)}$ denoting the event and cosmological-type horizon radii, respectively. 

\begin{figure*}[t]
 \centering
 \includegraphics[width=\textwidth]{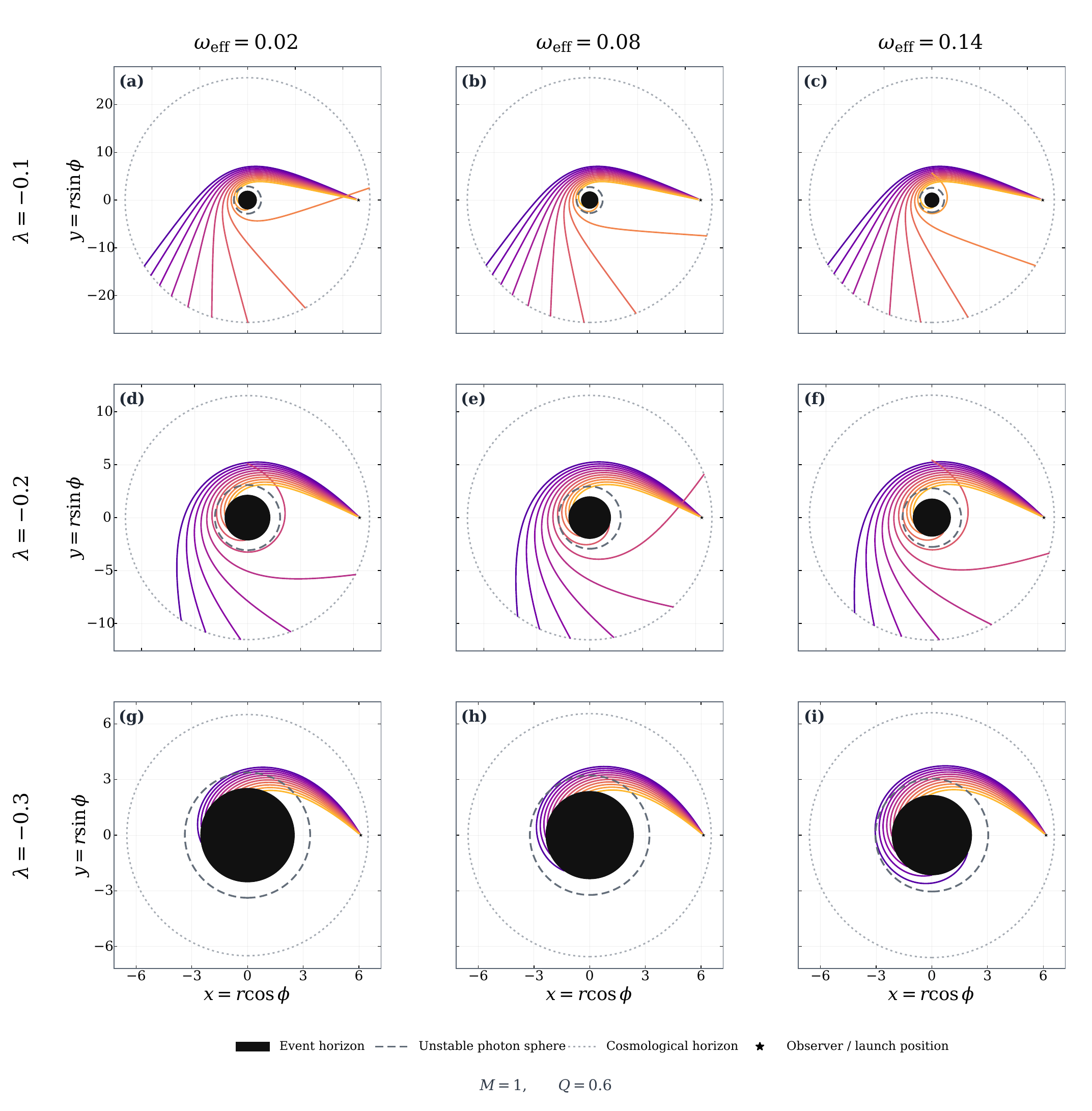}
 \caption{\justifying Null geodesics in the ASG-NLE black hole spacetime for RG-improvement
 scheme C. The rows correspond to $\lambda=-0.1,-0.2,-0.3$, while the columns
 correspond to $\omega_{\mathrm{eff}}=0.02,0.08,0.14$. We use $M=1$ and
 $Q=0.6$ throughout. The event horizon, unstable photon sphere,
 cosmological-type horizon, and static observer position are indicated in
 each panel. The trajectories are the numerical ray-tracing results.}
 \label{fig:geo_asg_scheme_C}
\end{figure*}

\begin{figure*}[t]
 \centering
 \includegraphics[width=\textwidth]{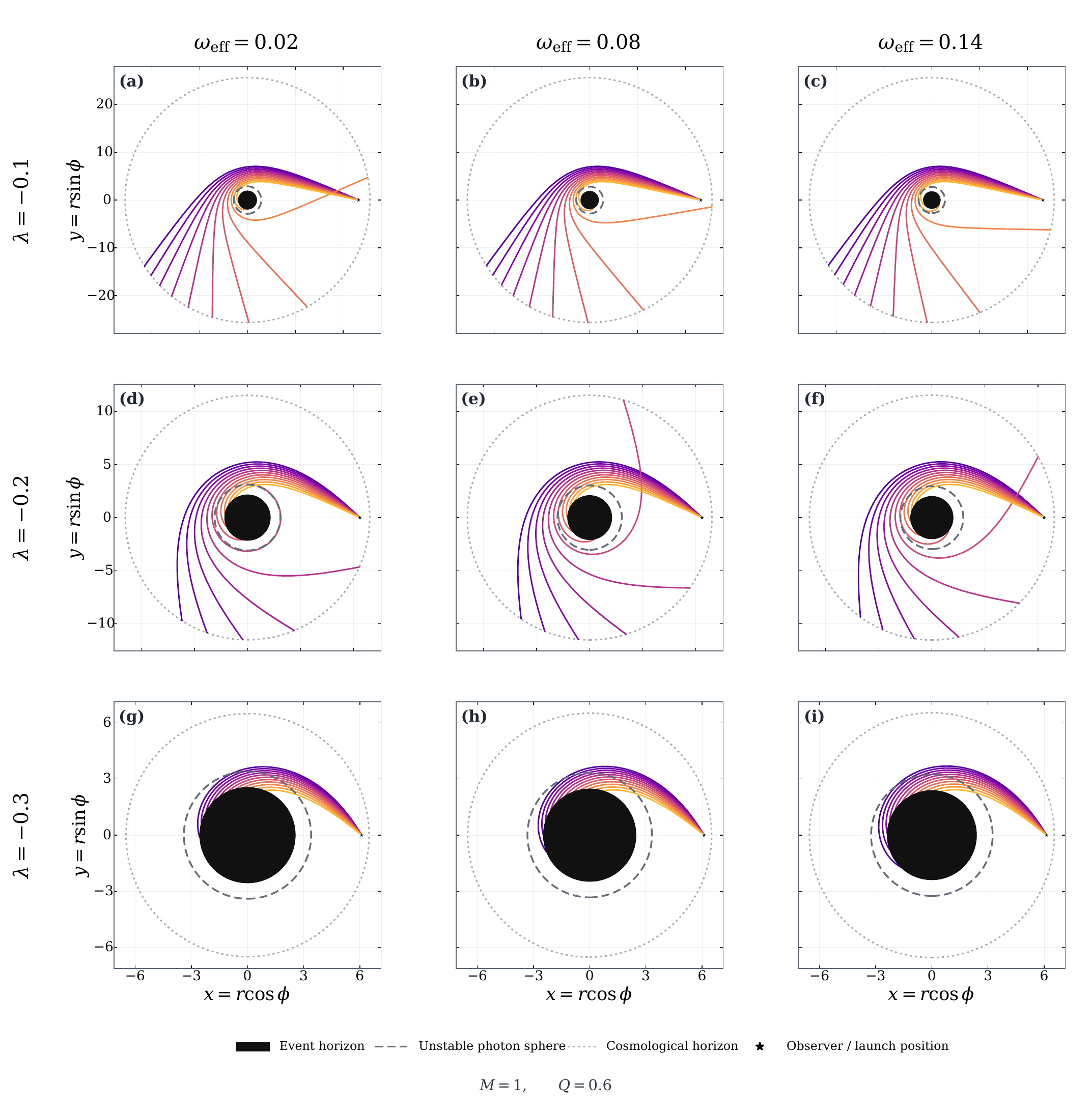}
 \caption{\justifying Null geodesic trajectories in scheme B, with $M=1$ and $Q=0.6$. The rows correspond to $\lambda=-0.1,-0.2,-0.3$, while the columns correspond to $\omega_{\mathrm{eff}}=0.02,0.08,0.14$. The event horizon, unstable photon sphere, cosmological-type horizon, and observer or launch position are indicated in each panel.}
\label{fig:geo_asg_scheme_B}
\end{figure*}

Figures~\ref{fig:geo_asg_scheme_C} and~\ref{fig:geo_asg_scheme_B} show the numerically integrated trajectories for schemes C and B, respectively. For both figures, we set $M=1$ and $Q=0.6$ and use the same grid of parameters: $\lambda=-0.1,-0.2,-0.3$ along the rows and $\omega_{\mathrm{eff}}=0.02,0.08,0.14$ along the columns. The black disk indicates the region enclosed by the event horizon, while the curves marking the unstable photon sphere and cosmological-type horizon provide reference scales for interpreting the trajectories. Depending on the impact parameter, incoming light rays either cross the event horizon or are deflected and propagate outward toward the cosmological-type horizon. The evolution of the trajectories across the panels reflects the combined dependence of the event horizon, the photon sphere, and the critical impact parameter on $\lambda$ and $\omega_{\mathrm{eff}}$. Since the radial scales and the admissible positions of static observers vary among configurations, the numerical values of $r_{\mathrm{ph}}^{(i)}$ and $b_{\mathrm{c}}^{(i)}$, rather than the apparent sizes of the trajectories alone, provide the appropriate basis for a quantitative comparison.

\begin{figure*}[t]
    \centering
    \includegraphics[width=\textwidth]{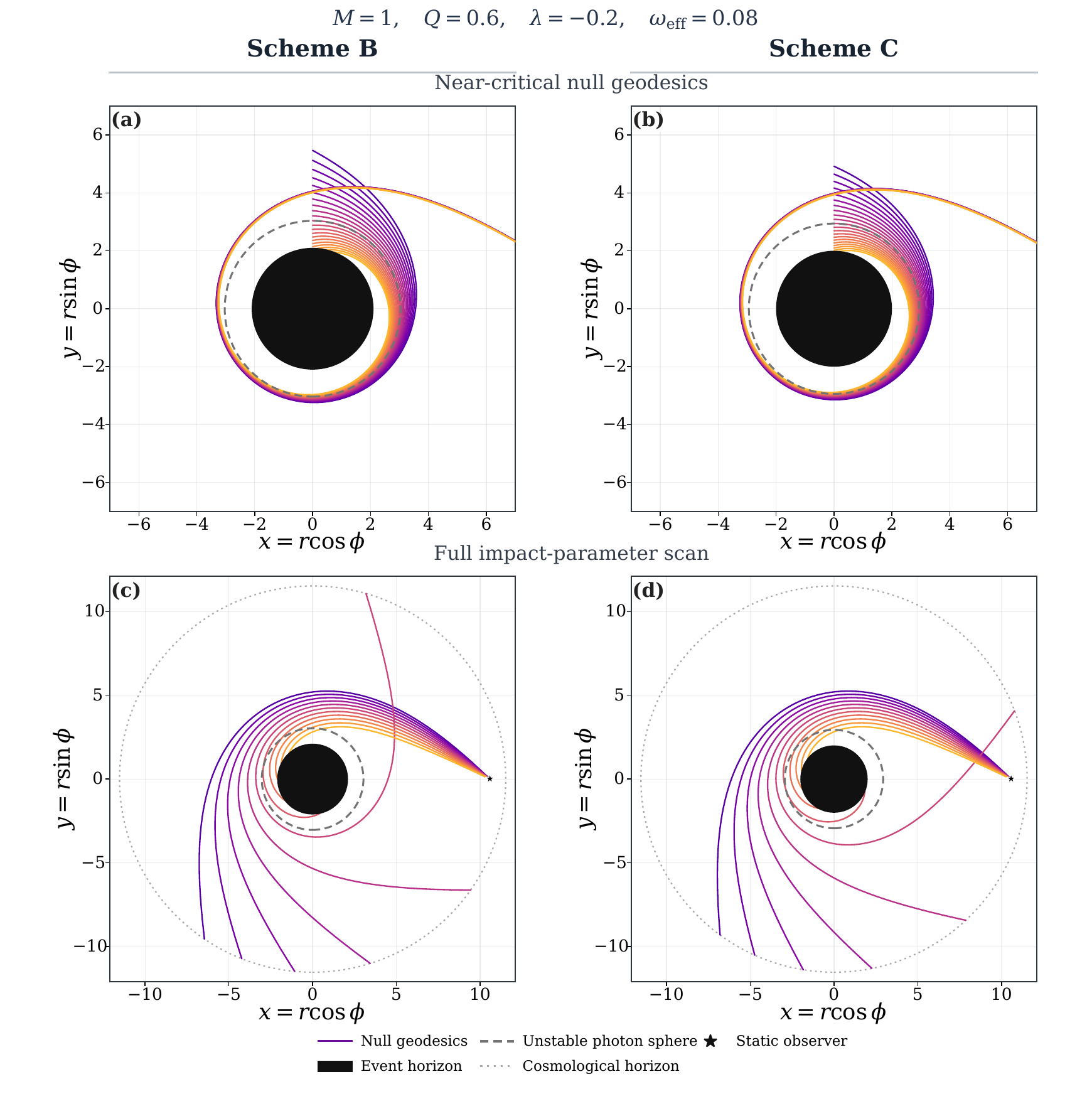}
    \caption{\justifying Comparison of null geodesics around the ASG-NLE black hole for the RG-improvement schemes B (left column) and C (right column). Panels (a) and (b) display photon trajectories near the corresponding critical impact parameters, whereas panels (c) and (d) show the full impact-parameter scans. The black regions represent the event horizons, while the dashed and dotted circles indicate the unstable photon spheres and cosmological-type horizons, respectively. The static observer's position is indicated by a black star in the lower panels. All configurations are calculated for $M=1$, $Q=0.6$, $\lambda=-0.2$, and $\omega_{\mathrm{eff}}=0.08$. Identical coordinate scales are employed within each row to facilitate a direct comparison between the two schemes.}
    \label{fig:comparison_orbits_b_c}
\end{figure*}

A direct comparison between the two RG-improvement prescriptions is presented in Fig.~\ref{fig:comparison_orbits_b_c}, for $M=1$, $Q=0.6$, $\lambda=-0.2$, and $\omega_{\mathrm{eff}}=0.08$. The upper panels display near-critical null trajectories, while the lower panels show broader impact-parameter scans. Although both schemes preserve the qualitative distinction between captured and scattered trajectories, they yield different characteristic radii. In particular, scheme B gives $r_h=2.0863$ and $r_{\mathrm{ph}}=3.0343$, compared with $r_h=1.9847$ and $r_{\mathrm{ph}}=2.9404$ in scheme C. The corresponding critical impact parameters are $b_c=7.3766$ and $b_c=7.2060$, respectively. These differences are consistent with the stronger suppression of the effective gravitational coupling in scheme C. The near-critical trajectories are particularly sensitive to these changes because they probe the vicinity of the unstable circular photon orbit.

\subsection{Black hole shadows}
\label{sec:asg_nled_shadow}

We now extend the null-geodesic analysis to the geometric shadow and the corresponding intensity distributions produced by a geometrically thin emitting disk. Our ray-tracing construction follows the phenomenological approach adopted in previous studies of Dymnikova and polymer black holes surrounded by quintessence \cite{Macedo:2025guc,Araujo:2025mpi}, adapted here to the RG-improved NLE geometries. Since the spacetime contains a cosmological-type horizon, the shadow must be characterized in the local orthonormal frame of a static observer satisfying Eq.~\eqref{eq:geo_asg_observer_region}. For the configurations selected below, we fix $r_{\mathrm{obs}}=10$, which lies outside the unstable photon sphere and within the static region in both RG-improvement schemes.

\clearpage
The four-velocity of such an observer is
\begin{equation}
 u^\mu_{\rm obs}=\frac{1}{\sqrt{f_i(r_{\rm obs})}}(\partial_t)^\mu.
 \label{eq:shadow_uobs}
\end{equation}
Projecting the photon four-momentum onto the local tetrad, the angular
radius of the geometric shadow is determined by the critical impact
parameter derived in the preceding subsection:
\begin{equation}
 \sin\alpha_{\rm sh}^{(i)}
  =\frac{b_c^{(i)}\sqrt{f_i(r_{\rm obs})}}{r_{\rm obs}}
  =\frac{r_{\rm ph}^{(i)}}{r_{\rm obs}}
  \sqrt{\frac{f_i(r_{\rm obs})}{f_i(r_{\rm ph}^{(i)})}}.
 \label{eq:shadow_angular}
\end{equation}
Hence, the observed angular size depends on both the photon sphere and the lapse function at the finite observer position. The quantity $b_c^{(i)}$ alone must not be interpreted as an angular shadow radius at spatial infinity, since no such static asymptotic observer is
available in this model when $\lambda<0$.

To construct intensity images, we adopt an infinitesimally thin, equatorial disk and a phenomenological GLM-type radial emissivity profile~\cite{Gralla:2020srx,Vincent:2022fwj}. In the emitter's frame it is taken to be
\begin{equation}
 I_{\rm em}(r;\mu,\sigma,\gamma)
 = \frac{\exp\!\left\{-\frac12\left[\gamma+
 \operatorname{arcsinh}\!\left(\frac{r-\mu}{\sigma}\right)\right]^2\right\}}
 {\sqrt{(r-\mu)^2+\sigma^2}}.
 \label{eq:shadow_glm}
\end{equation}
All images in this work use the light-ring (LR) prescription, $\gamma=-2$, $\mu=r_{\rm ph}^{(i)}$, and $\sigma=M/8$. The disk emitters are assumed to be static in the coordinate frame. For photons emitted at $r_{\rm em}$ and received at $r_{\rm obs}$, the corresponding gravitational redshift factor is
\begin{equation}
 g=\frac{\nu_{\rm obs}}{\nu_{\rm em}}
   =\sqrt{\frac{f_i(r_{\rm em})}{f_i(r_{\rm obs})}}.
 \label{eq:shadow_gfactor}
\end{equation}
The invariance of $I_\nu/\nu^3$ implies $I_{\nu,\rm obs}(\nu_{\rm obs})=g^3I_{\nu,\rm em}(\nu_{\rm obs}/g)$, whereas the bolometric intensity carries a factor $g^4$. Accordingly, the numerical thin-disk images are obtained by summing the first three intersections of the backward-traced rays with the equatorial plane,
\begin{equation}
 I_{\rm obs}\;\propto\;\sum_{n=1}^{3}
 \left[\frac{f_i(r_n)}{f_i(r_{\rm obs})}\right]^2
 I_{\rm em}(r_n).
 \label{eq:shadow_diskintensity}
\end{equation}
Here, $r_n$ denotes the radial position of the $n$th intersection between a backward-traced null trajectory and the equatorial emitting plane. Only intersections within the static emitting region are included in the intensity calculation. Each resulting image is normalized independently by its maximum intensity, allowing comparisons of image morphology and ring positions rather than absolute radiative fluxes. The static thin-disk model omits orbital Doppler shifts and absorption.

\begin{figure*}[t]
 \centering
 \includegraphics[width=\textwidth]{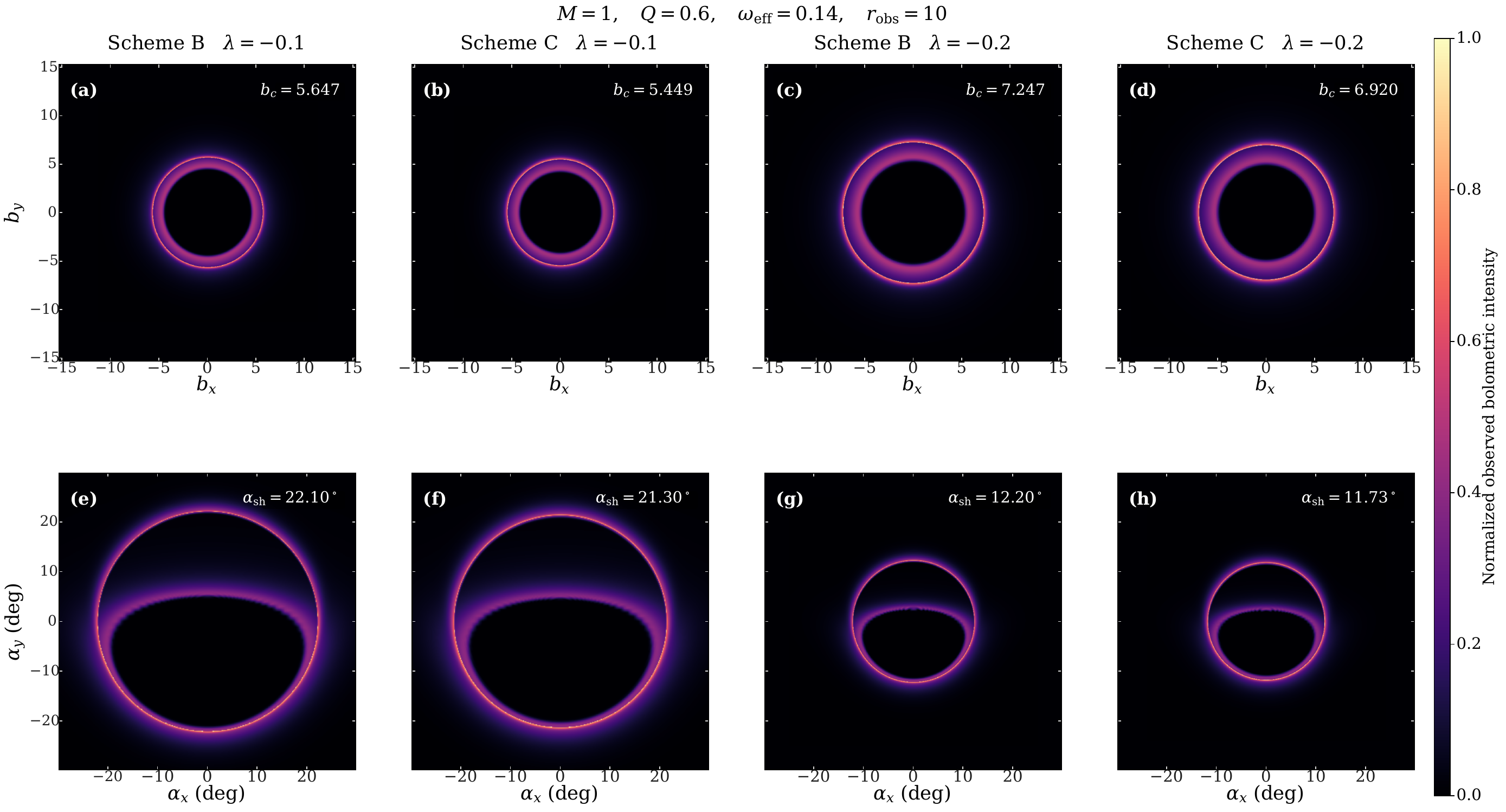}
 \caption{\justifying Normalized bolometric-intensity shadow images of the ASG-NLE black hole in the LR thin-disk model. The upper row shows the axial view in geometric impact-parameter coordinates $(b_x,b_y)$. The lower row shows the inclined view  ($\iota=70^\circ$) in local sky angles $(\alpha_x,\alpha_y)$.  From left to right, the columns correspond to scheme B at $\lambda=-0.1$, scheme C at $\lambda=-0.1$, scheme B at  $\lambda=-0.2$, and scheme C at $\lambda=-0.2$.  All panels have $M=1$, $Q=0.6$, $\omega_{\rm eff}=0.14$ and  $r_{\rm obs}=10$. Within each row the coordinate scales are identical, and the same normalized intensity range is displayed.  Each image was normalized separately, so the color scale should not be used for absolute flux comparisons.}
 \label{fig:asg_nled_shadows_selected}
\end{figure*}

We evaluated both the axial view and an inclined view with $\iota=70^\circ$, using $M=1$, $Q=0.6$, $\lambda=-0.1,-0.2$, and $\omega_{\rm eff}=0.02,0.08,0.14$ in both schemes. Of the configurations tested, the largest B-C differences in the angular shadow size are obtained at $\omega_{\rm eff}=0.14$. Figure~\ref{fig:asg_nled_shadows_selected} presents these configurations for the two values of $\lambda$. The complete numerical comparison, including the classical nonlinear-electrodynamics limit $\omega_{\rm eff}=0$ and the Reissner--Nordstr\"om baseline, is given in Table~\ref{tab:asg_nled_shadow_params}.

\begin{table*}[t]
\centering
\caption{\justifying Characteristic horizon and photon-sphere radii, critical impact parameters, and angular shadow radii for the Reissner--Nordstr\"om (RN), classical nonlinear electrodynamics (NLE), and RG-improved black hole geometries. All configurations have $M=1$, $Q=0.6$, and a static observer at $r_{\mathrm{obs}}=10$. The classical NLE solution corresponds to $\omega_{\mathrm{eff}}=0$, while the RN limit is recovered for $\lambda=\omega_{\mathrm{eff}}=0$. For $\lambda<0$, $r_c$ denotes the cosmological-type horizon. A dash indicates its absence.}
\label{tab:asg_nled_shadow_params}

\begingroup
\setlength{\tabcolsep}{5pt}
\renewcommand{\arraystretch}{1.12}
\small

\begin{tabular}{@{}lrrrrrrrr@{}}
\toprule
Model & $\lambda$ & $\omega_{\mathrm{eff}}$
& $r_-$ & $r_h$ & $r_{\mathrm{ph}}$
& $r_c$ & $b_c$ & $\alpha_{\mathrm{sh}}\,[^\circ]$ \\
\midrule

RN  &  0.0 & 0.00 & 0.2000 & 1.8000 & 2.7369 & --      & 4.8587 & 25.820 \\

\midrule

NLE & -0.1 & 0.00 & 0.1998 & 1.9530 & 2.9038 & 25.6250 & 5.8145 & 22.785 \\
\addlinespace[2pt]
B   & -0.1 & 0.02 & 0.3096 & 1.9330 & 2.8850 & 25.6262 & 5.7923 & 22.694 \\
B   & -0.1 & 0.08 & 0.4524 & 1.8666 & 2.8246 & 25.6298 & 5.7223 & 22.411 \\
B   & -0.1 & 0.14 & 0.6413 & 1.7867 & 2.7572 & 25.6335 & 5.6468 & 22.104 \\
\addlinespace[3pt]
C   & -0.1 & 0.02 & 0.3296 & 1.9123 & 2.8657 & 25.6274 & 5.7696 & 22.602 \\
C   & -0.1 & 0.08 & 0.5482 & 1.7652 & 2.7363 & 25.6347 & 5.6226 & 22.007 \\
C   & -0.1 & 0.14 & 0.9263 & 1.5258 & 2.5716 & 25.6419 & 5.4490 & 21.304 \\

\midrule

NLE & -0.2 & 0.00 & 0.1996 & 2.1751 & 3.1195 & 11.5141 & 7.5380 & 12.589 \\
\addlinespace[2pt]
B   & -0.2 & 0.02 & 0.3093 & 2.1543 & 3.0991 & 11.5173 & 7.4986 & 12.537 \\
B   & -0.2 & 0.08 & 0.4514 & 2.0863 & 3.0343 & 11.5268 & 7.3766 & 12.374 \\
B   & -0.2 & 0.14 & 0.6357 & 2.0075 & 2.9628 & 11.5363 & 7.2474 & 12.197 \\
\addlinespace[3pt]
C   & -0.2 & 0.02 & 0.3292 & 2.1328 & 3.0783 & 11.5205 & 7.4588 & 12.484 \\
C   & -0.2 & 0.08 & 0.5442 & 1.9847 & 2.9404 & 11.5395 & 7.2060 & 12.140 \\
C   & -0.2 & 0.14 & 0.8882 & 1.7729 & 2.7700 & 11.5584 & 6.9203 & 11.733 \\

\bottomrule
\end{tabular}

\endgroup
\end{table*}

\clearpage
For $\lambda=-0.1$ and $\omega_{\rm eff}=0.14$, the B and C schemes yield $b_c=5.6468$ and $5.4490$, respectively, and angular radii $\alpha_{\rm sh}=22.104^\circ$ and $21.304^\circ$. The corresponding difference is $0.801^\circ$, approximately $3.76\%$ of the C-scheme value. For $\lambda=-0.2$ at the same RG parameter, the critical impact parameters are $7.2474$ (B) and $6.9203$ (C), while the angular radii are $12.197^\circ$ (B) and $11.733^\circ$ (C), a difference of $0.464^\circ$ (about $3.95\%$ of the C-scheme value). Thus, scheme C yields a smaller geometric shadow than scheme B at fixed $\lambda$, $\omega_{\rm eff}$, and observer position, consistent with its stronger suppression of the running Newton coupling in the range considered.

At fixed $r_{\rm obs}=10$, changing $\lambda$ from $-0.1$ to $-0.2$ substantially reduces the angular shadow size, although the critical impact parameter $b_c$ increases. According to Eq.~\eqref{eq:shadow_angular}, the lapse factor $f_i(r_{\rm obs})$ also contributes to the local angle, and the chosen observer lies much closer to the cosmological-type horizon when $\lambda=-0.2$. The axial images retain the circular morphology expected from spherical symmetry, whereas the inclined thin-disk images display an asymmetric illuminated crescent and a dark emission-depleted region. The geometric shadow boundary remains circular, while the inclined disk changes the intensity distribution. The images illustrate the combined ASG and NLE effects in the adopted emission model.

\section{Conclusion}
\label{sec:conc}

We studied a nonlinear-electrodynamics deformation of the Reissner--Nordstr\"om geometry using a single curvature-based RG scale identification and two complete running-Newton-coupling prescriptions, schemes C and B. Both schemes render the central curvature invariants finite. The resulting core is anti-de Sitter-like for any fixed nonzero charge and de Sitter-like in the uncharged limit. This distinction follows from the different leading curvature terms of the corresponding classical seeds.

The horizon structure depends on the choice of RG trajectory. In the sampled parameter domain, increasing $\omega_{\mathrm{eff}}$ brings the inner and event horizons toward one another, changes the location of the cosmological-type horizon more weakly, and can recover three-horizon configurations that are absent in the corresponding classical model. Scheme C generally produces the larger shifts. The event-horizon temperature has a maximum between the limiting degenerate configurations, and the associated effective heat capacity changes sign there. The entropy comparison uses the effective first law along fixed-parameter families. Both schemes exhibit the $W^{0+}$ thermodynamic-topological class in the families investigated, despite quantitative differences in their temperature profiles and defect locations.

For a minimally coupled massless scalar probe, the transmission bounds respond differently to the two deformations: more negative $\lambda$ raises the lower bound in the configurations considered, while increasing $\omega_{\mathrm{eff}}$ lowers it. The null-geodesic calculation likewise distinguishes the RG trajectories through photon-sphere radii and critical impact parameters. Because the spacetime is not asymptotically flat when $\lambda<0$, the shadow size was evaluated for static observers at finite radii. Its dependence on the lapse function at the observer explains why an increased critical impact parameter need not correspond to a larger observed angular radius. The thin-disk images illustrate the corresponding background-metric geometry.

The comparison identifies common qualitative features of the two RG prescriptions and quantities sensitive to the choice of trajectory. Extending the analysis to running matter couplings, action-based entropy, and electromagnetic ray tracing in an NLE optical metric would connect these results to a broader dynamical description.

\section*{Acknowledgments}
\hspace{0.5cm} MCA would like to thank Funda\c{c}\~{a}o Cearense de Apoio ao Desenvolvimento Cient\'{i}fico e Tecnol\'{o}gico (FUNCAP) under process No. DC3-0235-00076.01.00/24, and Conselho Nacional de Desenvolvimento Cient\'{i}fico  e Tecnol\'{o}gico - Brasil (CNPq) under process No. 304145/2025-4 for financial support. JF would like to thank Alexandra Elbakyan and Sci-Hub, for removing all barriers in the way of science and the Conselho Nacional de Desenvolvimento Cient\'{i}fico e Tecnol\'{o}gico (CNPq) under the grant 304485/2023-3. CRM would like to thank CNPq by the partial support, grant 301122/2025-3. 

\bibliography{ref}

@article{Liu:2026xqf,
    author = "Liu, Hongguang and Soranidis, Ioannis",
    title = "{Regular ultracompact objects with anti{\textendash}de Sitter cores as polymerized vacuum solutions}",
    eprint = "2604.27880",
    archivePrefix = "arXiv",
    primaryClass = "gr-qc",
    doi = "10.1103/crgg-hkkr",
    journal = "Phys. Rev. D",
    volume = "114",
    number = "4",
    pages = "044066",
    year = "2026"
}

@article{Hennigar:2025yqm,
    author = "Hennigar, Robie A. and Kubiz{\v{n}}{\'a}k, David and Murk, Sebastian and Soranidis, Ioannis",
    title = "{Thermodynamics of regular black holes in anti-de Sitter space}",
    eprint = "2505.11623",
    archivePrefix = "arXiv",
    primaryClass = "gr-qc",
    doi = "10.1007/JHEP11(2025)121",
    journal = "JHEP",
    volume = "11",
    pages = "121",
    year = "2025"
}

@article{Akbarieh:2023rkk,
    author = "Akbarieh, Amin Rezaei and Ilkhchi, Pouneh Safarzadeh and Izadi, Yousef and Khoshrangbaf, Minou",
    title = "{Black holes in R2-dRGT massive gravity}",
    doi = "10.1142/S0219887823501967",
    journal = "Int. J. Geom. Meth. Mod. Phys.",
    volume = "20",
    number = "11",
    pages = "2350196",
    year = "2023"
}

@article{Gralla:2020srx,
    author = "Gralla, Samuel E. and Lupsasca, Alexandru and Marrone, Daniel P.",
    title = "{The shape of the black hole photon ring: A precise test of strong-field general relativity}",
    eprint = "2008.03879",
    archivePrefix = "arXiv",
    primaryClass = "gr-qc",
    doi = "10.1103/PhysRevD.102.124004",
    journal = "Phys. Rev. D",
    volume = "102",
    number = "12",
    pages = "124004",
    year = "2020"
}

@article{Vincent:2022fwj,
    author = "Vincent, Frederic H. and Gralla, Samuel E. and Lupsasca, Alexandru and Wielgus, Maciek",
    title = "{Images and photon ring signatures of thick disks around black holes}",
    eprint = "2206.12066",
    archivePrefix = "arXiv",
    primaryClass = "astro-ph.HE",
    doi = "10.1051/0004-6361/202244339",
    journal = "Astron. Astrophys.",
    volume = "667",
    pages = "A170",
    year = "2022"
}

@article{Hawking:1973uf,
    author = {Hawking, S. W. and Penrose, R.},
    title = "{The Singularities of Gravitational Collapse and Cosmology}",
    journal = {Proc. Roy. Soc. Lond. A},
    volume = {314},
    pages = {529--548},
    year = {1970},
    doi = {10.1098/rspa.1970.0021}
}

@incollection{Weinberg:1980gg,
    author = {Weinberg, Steven},
    title = {Ultraviolet divergences in quantum theories of gravitation},
    booktitle = {General Relativity: An Einstein Centenary Survey},
    editor = {Hawking, S. W. and Israel, W.},
    publisher = {Cambridge University Press},
    address = {Cambridge},
    pages = {790--831},
    year = {1979}
}

@article{Reuter:1996cp,
    author = {Reuter, M.},
    title = "{Nonperturbative evolution equation for quantum gravity}",
    journal = {Phys. Rev. D},
    volume = {57},
    pages = {971--985},
    year = {1998},
    doi = {10.1103/PhysRevD.57.971},
    eprint = {hep-th/9605030},
    archivePrefix = {arXiv},
    primaryClass = {hep-th}
}

@article{Souma:1999at,
    author = {Souma, W.},
    title = "{Nontrivial ultraviolet fixed point in quantum gravity}",
    journal = {Prog. Theor. Phys.},
    volume = {102},
    pages = {181--190},
    year = {1999},
    doi = {10.1143/PTP.102.181},
    eprint = {hep-th/9907027},
    archivePrefix = {arXiv},
    primaryClass = {hep-th}
}

@article{Lauscher:2001ya,
    author = {Lauscher, O. and Reuter, M.},
    title = "{Ultraviolet fixed point and generalized flow equation of quantum gravity}",
    journal = {Phys. Rev. D},
    volume = {65},
    pages = {025013},
    year = {2002},
    doi = {10.1103/PhysRevD.65.025013},
    eprint = {hep-th/0108040},
    archivePrefix = {arXiv},
    primaryClass = {hep-th}
}

@article{Litim:2003vp,
    author = {Litim, Daniel F.},
    title = {Fixed Points of Quantum Gravity},
    journal = {Phys. Rev. Lett.},
    volume = {92},
    pages = {201301},
    year = {2004},
    doi = {10.1103/PhysRevLett.92.201301},
    eprint = {hep-th/0312114},
    archivePrefix = {arXiv},
    primaryClass = {hep-th}
}

@article{Niedermaier:2006wt,
    author = {Niedermaier, M. and Reuter, M.},
    title = "{The Asymptotic Safety Scenario in Quantum Gravity}",
    journal = {Living Rev. Rel.},
    volume = {9},
    pages = {5},
    year = {2006},
    doi = {10.12942/lrr-2006-5},
    eprint = {hep-th/0606006},
    archivePrefix = {arXiv},
    primaryClass = {hep-th}
}

@article{Eichhorn:2018yfc,
    author = {Eichhorn, A.},
    title = "{An asymptotically safe guide to quantum gravity and matter}",
    journal = {Front. Astron. Space Sci.},
    volume = {5},
    pages = {47},
    year = {2019},
    doi = {10.3389/fspas.2018.00047},
    eprint = {1810.07615},
    archivePrefix = {arXiv},
    primaryClass = {hep-th}
}

@book{Percacci:2017fkn,
    author = {Percacci, Roberto},
    title = {{An Introduction to Covariant Quantum Gravity and Asymptotic Safety}},
    publisher = {World Scientific},
    year = {2017},
    series = {100 Years of General Relativity},
    volume = {3}
}

@book{Reuter:2019byg,
    author = {Reuter, Martin and Saueressig, Frank},
    title = {{Quantum Gravity and the Functional Renormalization Group: The Road towards Asymptotic Safety}},
    publisher = {Cambridge University Press},
    year = {2019}
}

@article{Bonanno:2020bil,
    author = {Bonanno, A. and Eichhorn, A. and Gies, H. and Pawlowski, J. M. and Percacci, R. and Reuter, M. and Saueressig, F. and Vacca, G. P.},
    title = "{Critical reflections on asymptotically safe gravity}",
    journal = {Front. Phys.},
    volume = {8},
    pages = {269},
    year = {2020},
    doi = {10.3389/fphy.2020.00269},
    eprint = {2004.06810},
    archivePrefix = {arXiv},
    primaryClass = {gr-qc}
}

@article{Bonanno:2000ep,
    author = {Bonanno, A. and Reuter, M.},
    title = "{Renormalization group improved black hole spacetimes}",
    journal = {Phys. Rev. D},
    volume = {62},
    pages = {043008},
    year = {2000},
    doi = {10.1103/PhysRevD.62.043008},
    eprint = {hep-th/0002196},
    archivePrefix = {arXiv},
    primaryClass = {hep-th}
}

@article{Ishibashi:2021kzn,
    author = "Ishibashi, Akihiro and Ohta, Nobuyoshi and Yamaguchi, Daiki",
    title = "{Quantum improved charged black holes}",
    eprint = "2106.05015",
    archivePrefix = "arXiv",
    primaryClass = "hep-th",
    doi = "10.1103/PhysRevD.104.066016",
    journal = "Phys. Rev. D",
    volume = "104",
    number = "6",
    pages = "066016",
    year = "2021"
}

@article{Ruiz:2021qfp,
    author = "Ruiz, O. and Tuiran, E.",
    title = {{Nonperturbative quantum correction to the Reissner-Nordstr{\"o}m spacetime with running Newton{\textquoteright}s constant}},
    eprint = "2112.12519",
    archivePrefix = "arXiv",
    primaryClass = "gr-qc",
    doi = "10.1103/PhysRevD.107.066003",
    journal = "Phys. Rev. D",
    volume = "107",
    number = "6",
    pages = "066003",
    year = "2023"
}

@article{Reuter:2010xb,
    author = {Reuter, M. and Tuiran, E.},
    title = {Quantum Gravity Effects in the Kerr Spacetime},
    journal = {Phys. Rev. D},
    volume = {83},
    pages = {044041},
    year = {2011},
    doi = {10.1103/PhysRevD.83.044041},
    eprint = {1009.3528},
    archivePrefix = {arXiv},
    primaryClass = {hep-th}
}

@article{Falls:2010he,
    author = "Falls, Kevin and Litim, Daniel F. and Raghuraman, Aarti",
    title = "{Black Holes and Asymptotically Safe Gravity}",
    eprint = "1002.0260",
    archivePrefix = "arXiv",
    primaryClass = "hep-th",
    doi = "10.1142/S0217751X12500194",
    journal = "Int. J. Mod. Phys. A",
    volume = "27",
    pages = "1250019",
    year = "2012"
}

@article{Bonanno:2001hi,
    author = {Bonanno, A. and Reuter, M.},
    title = {Cosmology of the Planck era from a renormalization group for quantum gravity},
    journal = {Phys. Rev. D},
    volume = {65},
    pages = {043508},
    year = {2002},
    doi = {10.1103/PhysRevD.65.043508},
    eprint = {hep-th/0106133},
    archivePrefix = {arXiv},
    primaryClass = {hep-th}
}

@article{Koch:2013owa,
    author = {Koch, B. and Saueressig, F.},
    title = {Black holes within Asymptotic Safety},
    journal = {Int. J. Mod. Phys. A},
    volume = {29},
    number = {8},
    pages = {1430011},
    year = {2014},
    doi = {10.1142/S0217751X14300117},
    eprint = {1401.4452},
    archivePrefix = {arXiv},
    primaryClass = {hep-th}
}

@incollection{Platania:2023bh,
    author = {Platania, Alessia},
    title = {Black Holes in Asymptotically Safe Gravity},
    booktitle = {Handbook of Quantum Gravity},
    editor = {Bambi, Cosimo and Modesto, Leonardo and Shapiro, Ilya},
    publisher = {Springer Nature Singapore},
    address = {Singapore},
    pages = {1031--1095},
    year = {2024},
    doi = {10.1007/978-981-99-7681-2_24},
    eprint = {2302.04272},
    archivePrefix = {arXiv},
    primaryClass = {gr-qc}
}

@incollection{Eichhorn:2022bhh,
    author = {Eichhorn, Astrid and Held, Aaron},
    title = "{Black holes in asymptotically safe gravity and beyond}",
    booktitle = {{Regular Black Holes: Towards a New Paradigm of Gravitational Collapse}},
    editor = {Bambi, Cosimo},
    pages = {131--183},
    publisher = {Springer Nature Singapore},
    year = {2023},
    eprint = {2212.09495},
    archivePrefix = {arXiv},
    primaryClass = {gr-qc}
}

@article{Spina:2025review,
    author = {Spina, Andrea},
    title = {Black Holes in Asymptotic Safety: A Review of Solutions and Phenomenology},
    journal = {International Journal of Gravitation and Theoretical Physics},
    volume = {1},
    number = {1},
    pages = {8},
    year = {2025},
    eprint = {2510.14552},
    archivePrefix = {arXiv},
    primaryClass = {gr-qc},
    doi = {10.53941/ijgtp.2025.100008}
}

@article{Bonanno:2025dry,
    author = "Bonanno, Alfio M. and Konoplya, Roman A. and Oglialoro, Giovanni and Spina, Andrea",
    title = "{Regular black holes from proper-time flow in quantum gravity and their quasinormal modes, shadow and Hawking radiation}",
    eprint = "2509.12469",
    archivePrefix = "arXiv",
    primaryClass = "gr-qc",
    doi = "10.1088/1475-7516/2025/12/042",
    journal = "JCAP",
    volume = "12",
    pages = "042",
    year = "2025"
}

@misc{Chen:2026qic,
    author = {Chen, Chiang-Mei and Ishibashi, Akihiro and Ohta, Nobuyoshi},
    title = {Consistency in the Quantum-Improved Charged Black Holes},
    year = {2026},
    eprint = {2605.14532},
    archivePrefix = {arXiv},
    primaryClass = {gr-qc}
}

@article{Muniz:2026ir,
    author = {Muniz, Celio Rodrigues and Rebou\c{c}as, Jonathan Alves and Lustosa, Francisco Bento and Sampaio, Francisco Tiago Barboza and de Oliveira, Leonardo Tavares},
    title = {Thermodynamic Properties and Shadow of a New, Improved Schwarzschild Black Hole in the Infrared Limit},
    journal = {Universe},
    volume = {12},
    number = {4},
    pages = {96},
    year = {2026},
    doi = {10.3390/universe12040096}
}

@article{Alencar:2026nis,
    author = {Alencar, G. and Crispim, T. M. and Muniz, C. R. and Nilton, M.},
    title = {New improved Schwarzschild black hole and its thermodynamics and topological classification},
    journal = {Annals of Physics},
    volume = {495},
    pages = {170756},
    year = {2026},
    doi = {10.1016/j.aop.2026.170756},
    eprint = {2603.05130},
    archivePrefix = {arXiv},
    primaryClass = {gr-qc}
}

@article{Ayon-Beato:1998hmi,
    author = {Ay\'on-Beato, E. and Garc\'ia, A.},
    title = "{Regular black hole in general relativity coupled to nonlinear electrodynamics}",
    journal = {Phys. Rev. Lett.},
    volume = {80},
    pages = {5056--5059},
    year = {1998},
    doi = {10.1103/PhysRevLett.80.5056},
    eprint = {gr-qc/9803022},
    archivePrefix = {arXiv},
    primaryClass = {gr-qc}
}

@article{Sorokin:2021tge,
    author = {Sorokin, Dmitri P.},
    title = "{Introductory Notes on Non-linear Electrodynamics and its Applications}",
    journal = {Fortsch. Phys.},
    volume = {70},
    number = {7-8},
    pages = {2200092},
    year = {2022},
    doi = {10.1002/prop.202200092}
}

@article{Russo:2024cec,
    author = {Russo, Jorge G. and Townsend, Paul K.},
    title = {Causality and Energy Conditions in Nonlinear Electrodynamics},
    journal = {JHEP},
    volume = {06},
    pages = {191},
    year = {2024},
    eprint = {2404.09994},
    archivePrefix = {arXiv},
    primaryClass = {hep-th},
    doi = {10.1007/JHEP06(2024)191}
}

@article{Russo:2026bhn,
    author = {Russo, Jorge G. and Townsend, Paul K.},
    title = {Black Holes and Causal Nonlinear Electrodynamics},
    journal = {JHEP},
    volume = {09},
    pages = {133},
    year = {2026},
    doi = {10.1007/JHEP09(2026)133},
    eprint = {2601.07789},
    archivePrefix = {arXiv},
    primaryClass = {hep-th}
}

@article{Galindo-Uriarte:2024rgy,
    author = "Galindo-Uriarte, Oscar and Breton, Nora",
    title = "{Nonlinear electromagnetic generalization of the Kerr-Newman solution with a cosmological constant}",
    eprint = "2406.17077",
    archivePrefix = "arXiv",
    primaryClass = "gr-qc",
    doi = "10.1103/PhysRevD.110.064021",
    journal = "Phys. Rev. D",
    volume = "110",
    number = "6",
    pages = "064021",
    year = "2024"
}

@article{AraujoFilho:2024xhm,
    author = "Ara{\'u}jo Filho, A. A.",
    title = {{Analysis of a nonlinear electromagnetic generalization of the Reissner{\textendash}Nordstr{\"o}m black hole}},
    eprint = "2410.12060",
    archivePrefix = "arXiv",
    primaryClass = "gr-qc",
    doi = "10.1140/epjc/s10052-025-14182-1",
    journal = "Eur. Phys. J. C",
    volume = "85",
    number = "4",
    pages = "454",
    year = "2025"
}

@article{AraujoFilho:2024lsi,
    author = "Ara{\'u}jo Filho, A. A.",
    title = {{Remarks on a nonlinear electromagnetic extension in AdS Reissner-Nordstr{\"o}m spacetime}},
    eprint = "2410.23165",
    archivePrefix = "arXiv",
    primaryClass = "gr-qc",
    doi = "10.1088/1475-7516/2025/01/072",
    journal = "JCAP",
    volume = "01",
    pages = "072",
    year = "2025"
}

@article{Wei:2022dzw,
    author = "Wei, Shao-Wen and Liu, Yu-Xiao and Mann, Robert B.",
    title = "{Black Hole Solutions as Topological Thermodynamic Defects}",
    eprint = "2208.01932",
    archivePrefix = "arXiv",
    primaryClass = "gr-qc",
    doi = "10.1103/PhysRevLett.129.191101",
    journal = "Phys. Rev. Lett.",
    volume = "129",
    number = "19",
    pages = "191101",
    year = "2022"
}

@article{Wei:2022oek,
    author = "Wei, Shao-Wen and Liu, Yu-Xiao",
    title = "{Topology of black hole thermodynamics}",
    journal = "Phys. Rev. D",
    volume = "105",
    number = "10",
    pages = "104003",
    year = "2022",
    doi = "10.1103/PhysRevD.105.104003"
}

@article{Wei:2024gfz,
    author = "Wei, Shao-Wen and Liu, Yu-Xiao and Mann, Robert B.",
    title = "{Universal topological classifications of black hole thermodynamics}",
    eprint = "2409.09333",
    archivePrefix = "arXiv",
    primaryClass = "gr-qc",
    doi = "10.1103/PhysRevD.110.L081501",
    journal = "Phys. Rev. D",
    volume = "110",
    number = "8",
    pages = "L081501",
    year = "2024"
}

@article{Wu:2023uwo,
    author = "Wu, Di",
    title = "{Topological classes of rotating black holes}",
    journal = "Phys. Rev. D",
    volume = "107",
    number = "2",
    pages = "024024",
    year = "2023",
    doi = "10.1103/PhysRevD.107.024024",
    eprint = "2211.15151",
    archivePrefix = "arXiv",
    primaryClass = "gr-qc"
}

@article{Wu:2024asq,
    author = "Wu, Di and Liu, Wentao and Wu, Shuang-Qing and Mann, Robert B.",
    title = "{Novel topological classes in black hole thermodynamics}",
    eprint = "2411.10102",
    archivePrefix = "arXiv",
    primaryClass = "hep-th",
    doi = "10.1103/PhysRevD.111.L061501",
    journal = "Phys. Rev. D",
    volume = "111",
    number = "6",
    pages = "L061501",
    year = "2025"
}

@article{Silva:2025iip,
    author = {Silva, A. A. M. and Alencar, G. and Muniz, C. R. and Nilton, M. and Landim, R. R.},
    title = {Topological Thermodynamics of Black Holes: Revisiting the methods of winding numbers calculation},
    journal = {Phys. Lett. B},
    volume = {879},
    pages = {140589},
    year = {2026},
    doi = {10.1016/j.physletb.2026.140589},
    eprint = {2511.06579},
    archivePrefix = {arXiv},
    primaryClass = {gr-qc}
}

@article{Visser1999,
  author  = {Visser, Matt},
  title   = {Some general bounds for 1-D scattering},
  journal = {Phys. Rev. A},
  volume  = {59},
  pages   = {427--438},
  year    = {1999},
  doi     = {10.1103/PhysRevA.59.427}
}

@article{Boonserm2008,
  author  = {Boonserm, Petarpa and Visser, Matt},
  title   = {Bounding the greybody factors for Schwarzschild black holes},
  journal = {Phys. Rev. D},
  volume  = {78},
  pages   = {101502},
  year    = {2008},
  doi     = {10.1103/PhysRevD.78.101502}
}

@article{Gray2018,
  author  = {Gray, Finnian and Visser, Matt},
  title   = {Greybody Factors for Schwarzschild Black Holes:
             Path-Ordered Exponentials and Product Integrals},
  journal = {Universe},
  volume  = {4},
  number  = {9},
  pages   = {93},
  year    = {2018},
  doi     = {10.3390/universe4090093}
}

@article{Moti:2018rho,
    author = "Moti, R. and Shojai, A.",
    title = "{On the cutoff identification and the quantum improvement in asymptotically safe gravity}",
    eprint = "1812.09135",
    archivePrefix = "arXiv",
    primaryClass = "gr-qc",
    doi = "10.1016/j.physletb.2019.04.062",
    journal = "Phys. Lett. B",
    volume = "793",
    pages = "313--319",
    year = "2019"
}

@article{Moti:2017orf,
    author = "Moti, R. and Shojai, A.",
    title = "{On the effect of renormalization group improvement on the cosmological power spectrum}",
    eprint = "1703.02733",
    archivePrefix = "arXiv",
    primaryClass = "gr-qc",
    doi = "10.1140/epjc/s10052-017-5510-5",
    journal = "Eur. Phys. J. C",
    volume = "78",
    number = "1",
    pages = "32",
    year = "2018"
}

@article{Koch:2013owa2,
    author = "Koch, Benjamin and Saueressig, Frank",
    title = "{Structural aspects of asymptotically safe black holes}",
    eprint = "1306.1546",
    archivePrefix = "arXiv",
    primaryClass = "hep-th",
    doi = "10.1088/0264-9381/31/1/015006",
    journal = "Class. Quant. Grav.",
    volume = "31",
    pages = "015006",
    year = "2014"
}

@book{dittrich1985effective,
  title={Effective Lagrangians in quantum electrodynamics},
  author={Dittrich, Walter and Reuter, Martin},
  year={1985},
  publisher={Springer}
}

@article{Pawlowski:2018swz,
    author = "Pawlowski, Jan M. and Stock, Dennis",
    title = "{Quantum-improved Schwarzschild-(A)dS and Kerr-(A)dS spacetimes}",
    eprint = "1807.10512",
    archivePrefix = "arXiv",
    primaryClass = "hep-th",
    doi = "10.1103/PhysRevD.98.106008",
    journal = "Phys. Rev. D",
    volume = "98",
    number = "10",
    pages = "106008",
    year = "2018"
}

@article{Reuter:2004nv,
    author = "Reuter, M. and Weyer, H.",
    title = "{Running Newton constant, improved gravitational actions, and galaxy rotation curves}",
    eprint = "hep-th/0410117",
    archivePrefix = "arXiv",
    reportNumber = "MZ-TH-04-14",
    doi = "10.1103/PhysRevD.70.124028",
    journal = "Phys. Rev. D",
    volume = "70",
    pages = "124028",
    year = "2004"
}

@article{Emoto:2005te,
    author = "Emoto, Hiroki",
    title = "{Asymptotic safety of quantum gravity and improved spacetime of black hole singularity by cutoff identification}",
    eprint = "hep-th/0511075",
    archivePrefix = "arXiv",
    month = "11",
    year = "2005"
}

@inproceedings{Reuter:2000nt,
    author = "Reuter, Martin",
    title = "{Newton's constant isn't constant}",
    eprint = "hep-th/0012069",
    archivePrefix = "arXiv",
    reportNumber = "MZ-TH-00-56",
    month = "12",
    year = "2000"
}

@article{Chen:2022xjk,
    author = "Chen, Chiang-Mei and Chen, Yi and Ishibashi, Akihiro and Ohta, Nobuyoshi and Yamaguchi, Daiki",
    title = "{Running Newton coupling, scale identification, and black hole thermodynamics}",
    eprint = "2204.09892",
    archivePrefix = "arXiv",
    primaryClass = "hep-th",
    doi = "10.1103/PhysRevD.105.106026",
    journal = "Phys. Rev. D",
    volume = "105",
    number = "10",
    pages = "106026",
    year = "2022"
}

@article{Macedo:2025guc,
    author = "Mac{\^e}do, M. H. and Furtado, J. and Landim, R. R.",
    title = "{Dymnikova black hole surrounded by quintessence}",
    eprint = "2507.03701",
    archivePrefix = "arXiv",
    primaryClass = "gr-qc",
    doi = "10.1140/epjc/s10052-025-15266-8",
    journal = "Eur. Phys. J. C",
    volume = "86",
    number = "1",
    pages = "57",
    year = "2026"
}

@article{Araujo:2025mpi,
    author = "Ara{\'u}jo, M. C. and Lima, J. G. and Muniz, C. R. and Furtado, J.",
    title = "{Polymer black hole surrounded by quintessence}",
    eprint = "2507.07372",
    archivePrefix = "arXiv",
    primaryClass = "gr-qc",
    doi = "10.1140/epjp/s13360-026-07424-y",
    journal = "Eur. Phys. J. Plus",
    volume = "141",
    number = "3",
    pages = "217",
    year = "2026"
}

\end{document}